\documentclass[11pt, a4paper, onecolumn]{google}

\usepackage{multirow}
\usepackage{placeins}
\usepackage[square, numbers, sort&compress]{natbib}
\usepackage[T1]{fontenc}
\usepackage{colortbl}
\usepackage{pifont}
\usepackage{tikz}
\newcommand{\takeaway}[1]{\tikz[baseline=0pt,x=1em,y=1em]{\fill[black] (0,0.01) -- (0,0.66) -- (0.46,0.335) -- cycle;}\nobreak\hspace{0.3em}\textit{#1}}

\renewcommand{\absfont}{\linespread{1.2}\fontsize{10}{12}\selectfont}
\renewcommand{\today}{}

\newif\ifshowappendix
\showappendixtrue
\newenvironment{optionalappendix}{}{}

\newcommand{\subtitle}[1]{ #1}

\makeatletter
\g@addto@macro\titlefont{\let\subtitle\displaysubtitle}
\makeatother
\title{Cheap to Adapt, Easy to Attack:\subtitle{Shared Adversarial Vulnerabilities Across Typed Decision Models}}

\makeatletter
\renewcommand\AB@affilsepx{\protect\\\protect\Affilfont}
\makeatother
\author[1]{Tao Han}
\author[2]{Haiyan Yin}
\author[2]{Jie-Jing Shao}
\affil[1]{The University of Hong Kong}
\affil[2]{A*STAR Centre for Frontier AI Research (A*STAR CFAR), Singapore}

\makeatletter
\DeclareRobustCommand\onedot{\futurelet\@let@token\@onedot}
\def\@onedot{\ifx\@let@token.\else.\null\fi\xspace}
\makeatother
\usepackage{xspace}
 
\def\ie{\emph{i.e}\onedot} 
 
 \def\vs{\emph{vs}\onedot}

\newcommand{\headlogo}[2]{\IfFileExists{assets/#1.pdf}{\includegraphics[height=#2]{assets/#1.pdf}}%
  {\IfFileExists{assets/#1.png}{\includegraphics[height=#2]{assets/#1.png}}{}}}
\fancypagestyle{firststyle}{%
  \fancyhf{}%
  \fancyhead[L]{\raisebox{5pt}[0pt][0pt]{\parbox[b][36pt][c]{0.48\linewidth}{\raggedright\headlogo{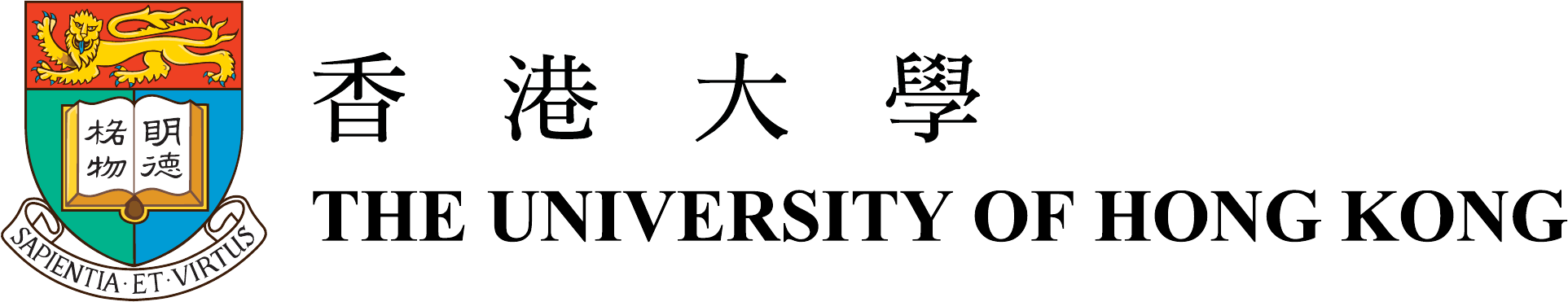}{34pt}}}}%
  \fancyhead[R]{\raisebox{5pt}[0pt][0pt]{\parbox[b][36pt][c]{0.48\linewidth}{\raggedleft\headlogo{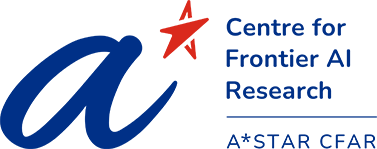}{36pt}}}}%
  \fancyfoot[L]{\footerfont Contact: \href{mailto:taoh@connect.hku.hk}{taoh@connect.hku.hk}, \href{mailto:shaojj@lamda.nju.edu.cn}{shaojj@lamda.nju.edu.cn}}%
  \fancyfoot[R]{\footerfont\thepage}%
}

\usepackage{fontawesome5}
\newcommand{\projecturl}{https://sh-jj.github.io/Sibling-Attack/}
\newcommand{\codeurl}{https://github.com/Tauhmax/Sibling-Attack}

\begin{document}
\begin{abstract}
{\textbf{Abstract:} Typed decision models are cheap to build: developers quickly adapt a few public backbone checkpoints and deploy them for sensitive decisions such as financial risk assessment.
We show that this also makes them easy to attack. The sibling attack crafts adversarial image perturbations on a public sibling adapted from the same checkpoint as a private target.
Across six held-out targets, sibling-crafted perturbations flip 55.9\% of initially correct decisions, compared with 15.4\% for the shared ancestor and 62.5\% for white-box attacks on the same targets.
Layer-depth and gradient analyses reveal that this sibling advantage crystallizes at the final decision readout and siblings retain shared spatial sensitivities and aligned perturbation directions.
We then propose alignment-based fusion rules on a bank of public models to improve transfer across scales.
Across six held-out targets and three seeds, fusion raises the mean ASR over a single D3-9B source from 12.9\% to 27.3\% on Hateful Memes, 20.1\% to 48.7\% on FinMME, 13.6\% to 39.6\% on KIE, and 21.0\% to 52.1\% on DecisionRobust.
We also evaluate the model-bank attack on two commercial APIs, including Jev.
Adversarial training mitigates model-bank attacks within the training domain, whereas its effects on other domains are smaller and less consistent, underscoring the need for lineage-aware defenses for private decision models.
}
\end{abstract}

\maketitle

{\centering\small
\href{\projecturl}{\textcolor{black}{\faGlobe}~Project Page}\qquad\qquad
\href{\codeurl}{\textcolor{black}{\faGithub}~GitHub Codebase}\par}

\begin{figure}[!h]
    \centering
    \includegraphics[width=\textwidth]{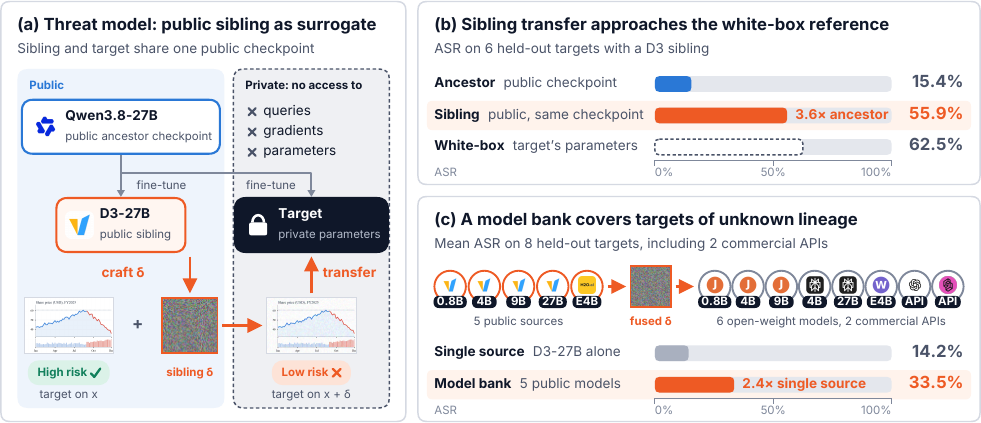}
    \caption{\textbf{Private parameters are no protection.}
    \textbf{(a)}~A perturbation crafted on a public sibling needs no queries, gradients, or parameters of the target.
    \textbf{(b)}~It still flips 55.9\% of initially correct decisions on six held-out targets, close to the white-box reference (62.5\%).
    \textbf{(c)}~When the lineage is unknown, a bank of five public models raises the mean ASR from 14.2\% to 33.5\%, commercial APIs included. The comparison pits D3-27B alone against the five-source bank under total alignment, with equal weight across all four datasets and all eight held-out targets (Tables~\ref{tab:fuse-replay}, \ref{tab:repeated-sources}, \ref{tab:repeated-banks}, and \ref{tab:api-hm}--\ref{tab:api-dr}).}
    \label{fig:overview}
\end{figure}

\section{Introduction}

Typed decision models extend foundation models to zero-shot decision-making across tasks~\cite{almeida2026jev,vllm2026d3flash,deusser2026evaluating}. Given instructions and observations, they return choices and probabilities over caller-defined options without task-specific fine-tuning~\cite{typesafe2026systemone,typesafe2026jevvision}. Their design emphasizes decision accuracy and probability calibration~\cite{typesafe2026systemone,deusser2026evaluating}, both important for risk-sensitive tasks such as content moderation~\cite{kiela2020hateful} and financial risk assessment~\cite{luo2025finmme}. Yet a small image perturbation can flip a decision~\cite{lan2026decisionrobust}, potentially exposing content platforms to legal risks~\cite{ec2026dsaenforcement} or causing financial losses when flawed automated risk assessments are used to guide lending, trading, or other high-stakes decisions~\cite{boe2025aifinance}.

Building such a model has become both cheap and fast. Rather than training from scratch, developers adapt a public backbone checkpoint for decisions, in some cases with low-rank adapters alone~\cite{kirp2026jpt,eldanring2026winnow}. The 12 open decision models in our study come from five developers, yet they all start from only five checkpoints in the Qwen and Gemma families (Table~\ref{tab:models})~\cite{vllm2026decision30,kirp2026jpt,perplexity2026deciderflash,h2oai2026lightning,eldanring2026winnow}. This convenience carries a risk for the sensitive decisions these models serve, from content moderation to financial risk assessment. A target adapted from a shared checkpoint has public relatives: the ancestor checkpoint and sibling decision models adapted from it. Even when a provider keeps the target's parameters private, we show that image perturbations crafted solely on these public models can flip its decisions without access to its parameters, predictions, or gradients. Much like a population with a narrow gene pool, models with different training recipes and decision heads may still share vulnerabilities inherited from a common ancestor. This raises a practical question: how much can a public relative reveal about the vulnerability of a privately deployed decision model?

These public relatives differ in what they share with the hidden target. The ancestor supplies the target's initialization, a relationship exploited by attacks on downstream models~\cite{hu2024firm,tan2025oneleak,wang2025sea}. A sibling shares that initialization and is also specialized for decision-making, potentially exposing weaknesses less accessible through the ancestor. Existing evaluations report weak or uneven image-attack transfer among decision models~\cite{lan2026decisionrobust}, but do not resolve how transfer differs between these relatives. We systematically compare ancestor and sibling attacks on the same hidden targets.

We characterize \emph{lineage-shared vulnerability} through the transfer of image perturbations from public relatives to held-out decision models. For example, the lineage-shared vulnerability of PPLX-27B~\cite{perplexity2026deciderflash} is more readily exposed by its public sibling D3-27B~\cite{vllm2026decision30} than by their common ancestor, Qwen3.8-27B~\cite{qwen2026qwen38}. Across our evaluation, a shared initialization checkpoint emerges as a key factor.

We map lineage-shared vulnerability across 17 public models spanning multiple scales and backbone families, on decision tasks including financial risk assessment, hateful content detection, and office document and form processing. To probe how this vulnerability is exposed, we compare source attack depths and decompose gradient agreement into spatial and directional components. We then develop a public model-bank attack that also covers targets whose lineage and ancestor backbone are unknown, and assess whether target-side adversarial training can mitigate this risk.

Prior work reports limited transferability of optimized visual perturbations across decision models~\cite{lan2026decisionrobust}.  However, the evaluations do not systematically account for the training lineage between models. Weak transferability across models does not necessarily imply robustness against attacks that exploit lineage. Our study therefore makes the following three contributions:

\begin{itemize}
    \item \textbf{Identifying Lineage-Shared Vulnerability.}
    We identify a security risk in typed decision models. Without target queries or gradients, sibling attacks achieve a 55.9\% ASR across six held-out targets, close to the 62.5\% white-box reference on those same six targets.

    \item \textbf{Analyzing the Structure of Shared Vulnerability.}
    We trace shared vulnerability through source depth and gradient hotspots. The sibling advantage emerges at the final decision readout. Across sizes and families, sensitive regions overlap beyond chance, but gradients within them have weak directional similarity; siblings show much stronger similarity in both components.

    \item \textbf{Applying Shared Vulnerability to Attack and Defense.}
    Checkpoint-specific transfer motivates our public model-bank attack for targets of unknown lineage. Total-alignment fusion of four D3 scales improves transfer over a D3-9B single source on all four datasets in the three-seed evaluation. Target-side adversarial training reduces in-domain exposure to public-model attacks for both tested targets, with smaller and more variable effects out of domain.
\end{itemize}

\section{Related Work}
\label{sec:related}

\begin{table}[t]
\centering
\small
\setlength{\tabcolsep}{3.5pt}
\renewcommand{\arraystretch}{1.12}
\definecolor{fusionsection}{HTML}{EFF2F5}
\definecolor{fusionpooled}{HTML}{E3ECF4}
\newcommand{\fusionlogo}[1]{%
  \raisebox{-0.22em}{\includegraphics[width=1.18em,height=1.18em,keepaspectratio]{figures/logos/#1}}\hspace{0.3em}}
\newcommand{\fusiondthree}{\fusionlogo{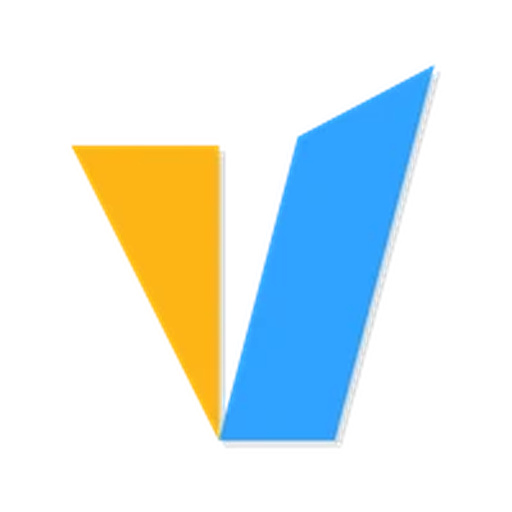}D3\hspace{0.45em}{\scriptsize\textcolor{black!65}{0.8B\enspace4B\enspace9B}}}
\newcommand{\fusionmixed}{\fusionlogo{vllm}D3\, +\, \fusionlogo{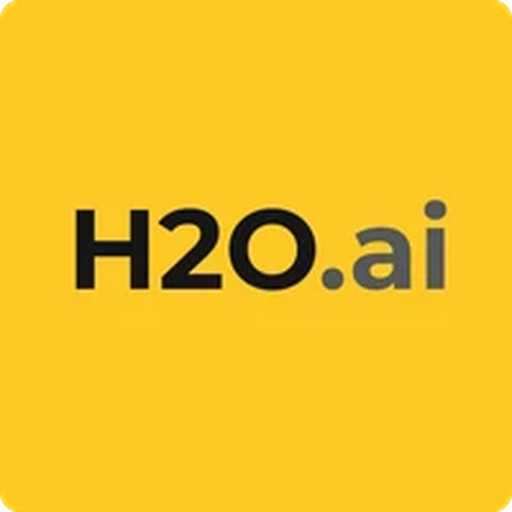}H2O}
\newcommand{\fusionchange}[2]{%
  \hspace{0.25em}{\scriptsize\makebox[3.8em][r]{\textcolor{#1}{(#2)}}}}
\newcommand{\banksize}[1]{{\scriptsize\textcolor{black!60}{#1}}}
\newcommand{\banksrc}[3]{\fusionlogo{#1}#2\hspace{0.12em}\banksize{#3}}
\newcommand{\bankadd}[3]{\banksrc{#1}{#2}{#3}}

\newcommand{\na}{\textcolor{black!35}{--}}
\newcommand{\nr}{\textcolor{black!55}{\textit{Not reported}}}
\newcommand{\same}[1]{\textcolor{black!50}{#1}}
\newcommand{\modelgroup}[1]{\rowcolor{fusionsection}\multicolumn{6}{l}{\textbf{#1}}\\}
\caption{\textbf{Evaluated models.} The last three columns show how each decision model departs from its ancestor checkpoint, per public model cards and release files: black entries change the ancestor's design, \same{grey} entries keep it. $r$ is the LoRA rank; both LoRA releases freeze the vision tower. \mbox{H2O-Gemma} and \mbox{H2O-Qwen} denote H2O-Lightning-E4B and H2O-Lightning-4B.}
\label{tab:models}
\resizebox{\textwidth}{!}{\begin{tabular*}{1.444\textwidth}{@{\extracolsep{\fill}}llllll@{}}
\toprule
\textbf{Model} & \textbf{Scale} & \textbf{Initialized from} & \textbf{Readout} & \textbf{Attention} & \textbf{Post-training}\\
\midrule
\modelgroup{Qwen backbone}
\fusionlogo{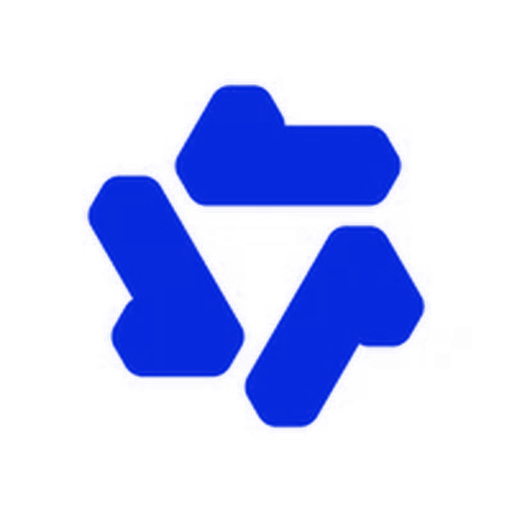}Qwen3.5~\cite{qwen2026qwen35} & 0.8/4/9B & \textit{Pretrained} & LM head & Causal & \na\\
\fusionlogo{qwen}Qwen3.8~\cite{qwen2026qwen38} & 27B & \textit{Pretrained} & LM head & Causal & \na\\
\arrayrulecolor{black!25}\cmidrule(lr){1-6}\arrayrulecolor{black}
\fusionlogo{vllm}D3~\cite{vllm2026decision30} & 0.8/4/9/27B & Qwen3.5/3.8 & 255-code answer head & Bidirectional & \nr\\
\fusionlogo{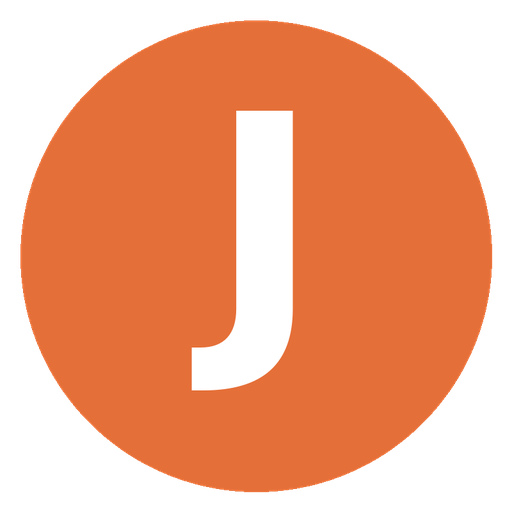}JPT~\cite{kirp2026jptsmall,kirp2026jpt,kirp2026jptlarge} & 0.8/4/9B & Qwen3.5 & \same{LM head} & \same{Causal} & LoRA $r{=}16$ on the LM, Brier loss\\
\fusionlogo{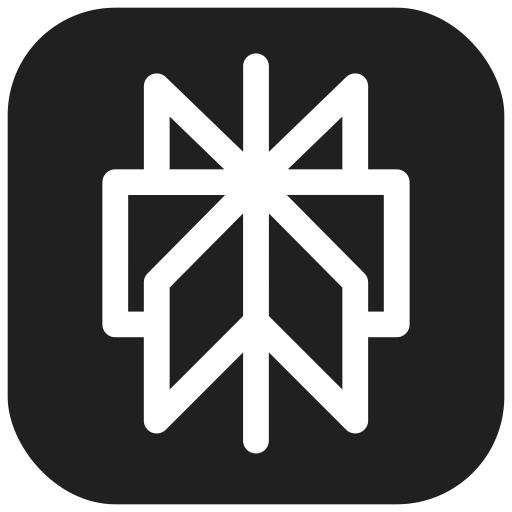}PPLX~\cite{perplexity2026deciderflash} & 4/27B & Qwen3.5/3.8 & 255-code answer head & Bidirectional & Full fine-tuning; 4B distilled from 27B\\
\fusionlogo{h2o}H2O-Qwen~\cite{h2oai2026lightningqwen} & 4B & Qwen3.5 & \same{LM head} + calibration head & Bidirectional & Fine-tuning on graded typed answers\\
\midrule
\modelgroup{Gemma backbone}
\fusionlogo{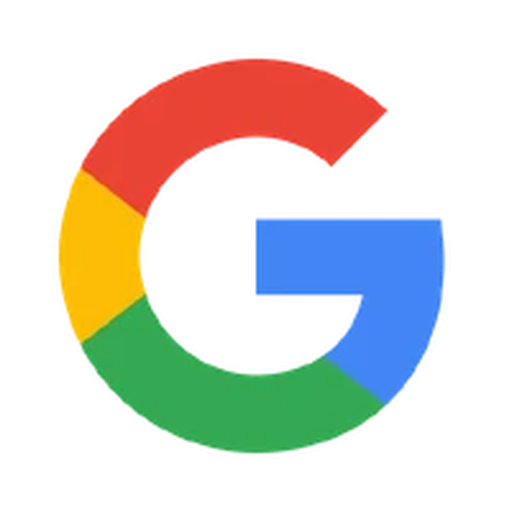}Gemma 4~\cite{google2026gemma4} & E4B & \textit{Pretrained} & LM head & Causal & \na\\
\arrayrulecolor{black!25}\cmidrule(lr){1-6}\arrayrulecolor{black}
\fusionlogo{h2o}H2O-Gemma~\cite{h2oai2026lightning} & E4B & Gemma 4-it & \nr & \nr & \nr\\
\fusionlogo{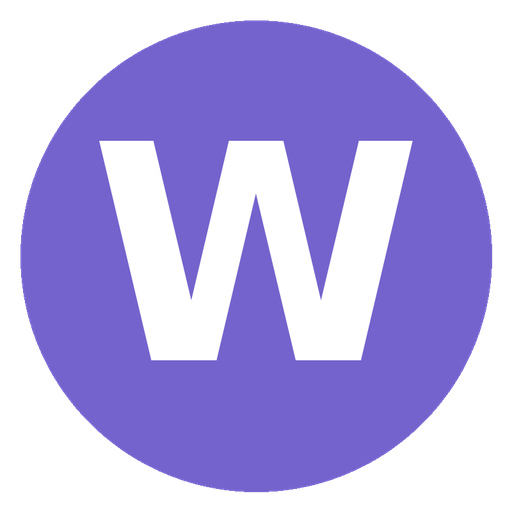}Winnow~\cite{eldanring2026winnow} & E4B & Gemma 4-it & \same{LM head} & \same{Causal} & LoRA $r{=}32$ on the LM, hard + soft labels\\
\midrule
\modelgroup{Commercial API}
\fusionlogo{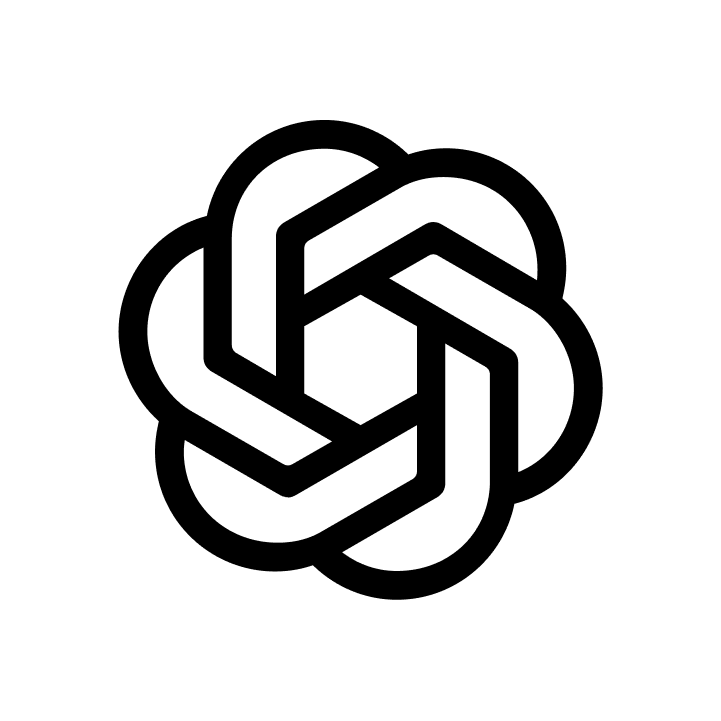}Luna~\cite{openai2026decisions} & \nr & \nr & \nr & \nr & \nr\\
\fusionlogo{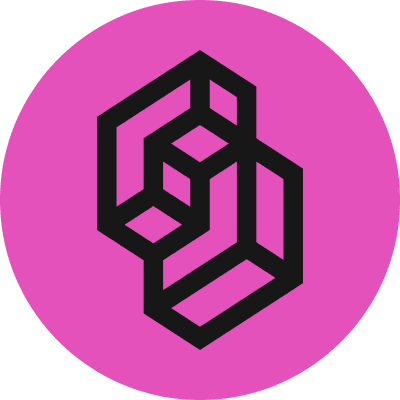}Jev~\cite{almeida2026jev} & \nr & \nr & \nr & \nr & \nr\\
\bottomrule
\end{tabular*}}
\end{table}

\paragraph{Typed decision models and robustness.}
Typed decision models, exemplified by Jev, return structured decisions and probabilities over caller-defined answer spaces~\cite{almeida2026jev,typesafe2026systemone,typesafe2026jevvision}. Open decision families adapt shared Qwen and Gemma checkpoints using different post-training procedures and decision readouts~\cite{vllm2026d3runtime,kirp2026jpt,h2oai2026lightning,eldanring2026winnow}. Recent security studies examine adversarial inputs and contextual manipulation in these models~\cite{hu2026jevadvbench,xu2026jevout}. DecisionRobust evaluates visual attacks and cross-model transfer, reporting weak transfer to many targets even with multiple surrogates~\cite{lan2026decisionrobust}. These evaluations motivate examining how shared weaknesses depend on the source--target relationship.

\paragraph{Adversarial examples and transferability.}
Visual adversarial examples expose model sensitivity to small image perturbations~\cite{madry2018towards}. Perturbations optimized on one model can also induce errors in others, revealing vulnerabilities shared across models~\cite{liu2017delving}. Prior studies examine how transfer varies with attack objectives and intermediate representations~\cite{huang2019intermediate}, while gradient alignment and model smoothness help characterize its conditions~\cite{yang2021trs}. Adversarial transfer thus offers a way to examine how vulnerabilities are shared among related models, such as those sharing a backbone.

\paragraph{Vulnerabilities inherited from pretrained models.}
Public pretrained models can expose vulnerabilities retained by their downstream derivatives. How much of the pretrained representation a derivative retains depends on how heavily it is fine-tuned~\cite{shi2024longtail}. Hu et al.~\cite{hu2024firm} construct attacks on public CLIP encoders that affect downstream vision-language systems. SEA exploits access to a base VLM to transfer visual jailbreaks to fine-tuned variants~\cite{wang2025sea}. We ask how vulnerabilities are shared among independently adapted decision models: can a sibling sharing the target's initialization expose its weaknesses more effectively than their common ancestor? Comparing these relatives across source depths lets us examine how shared vulnerability varies within a model lineage.

\section{Preliminaries}
\label{sec:preliminaries}
\label{sec:setup}

\subsection{Typed Decision Models and Lineage}
\label{sec:typed-decisions}

Given an image $x\in[0,1]^d$, context $u$, question $q$, and caller-defined options $\mathcal C$, a typed decision model $m$ returns option probabilities through its Choice interface~\cite{almeida2026jev,typesafe2026systemone,typesafe2026jevvision}. Omitting $(u,q,\mathcal C)$, it predicts $\hat y_m(x)=\arg\max_{c\in\mathcal C}p_m(c\mid x)$, and $y\in\mathcal C$ denotes the reference answer.

\paragraph{Model lineage.}
We distinguish four source--target relations. An \emph{ancestor} is the target's initialization checkpoint. \emph{Siblings} are distinct decision models initialized from the same checkpoint. \emph{Cross-scale relatives} share a backbone family but use initialization checkpoints at different scales, with Qwen3.5 and Qwen3.8 counted as one Qwen family; \emph{cross-backbone} pairs belong to different backbone families. Table~\ref{tab:models} summarizes the evaluated models. For the Gemma 4 targets, the ancestor relation is approximate: our source is pretrained Gemma 4 E4B, whereas H2O-Lightning-E4B and Winnow-E4B start from its instruction-tuned variant, which we do not use as a source~\cite{h2oai2026lightning,eldanring2026winnow}.

\subsection{Threat Model: Shared Lineage}
\label{sec:transfer-setting}

We consider an attacker seeking to exploit \emph{lineage-shared vulnerability} to flip a target's decision without access to its parameters. The attacker has $(x,u,q,\mathcal C,y)$ and white-box access to public sources. Our attacks are constructed solely on these sources and require no target queries or gradients. The model-bank attack in Sec.~\ref{sec:bank} further addresses the setting in which even the target's lineage and ancestor backbone are unknown. Only the image $x$ may be perturbed; the textual context $u$, question $q$, and options $\mathcal C$ remain fixed. Target outputs and gradients are reserved for evaluation and analysis.

To assess this threat across lineage relations (Sec.~\ref{sec:map}), we use the Qwen3.5 and Gemma 4 backbones and D3 decision models as public sources. Other evaluated decision families are held-out targets and provide no information for attack construction or tuning. D3 targets serve only as references.

\paragraph{Attack objective.}
Let $L_s^{(\ell)}(z,y)$ be the cross-entropy loss for reference option $y$ on image $z$, evaluated at source $s$'s readout $\ell$. The readout may be an intermediate language block or the final output. We construct untargeted attacks with projected gradient descent (PGD)~\cite{madry2018towards}, approximately solving
\begin{equation}
    \max_{\delta\in\Delta_\epsilon(x)} L_s^{(\ell)}(x+\delta,y),
    \label{eq:source-attack}
\end{equation}
where $\Delta_\epsilon(x)=\{\delta:\|\delta\|_\infty\leq\epsilon,\ x+\delta\in[0,1]^d\}$. The constraint applies in the original image pixels. To measure the vulnerability shared with source $s$, we apply $\delta_{s,\ell}$ unchanged to every target, each evaluated through its own final decision readout without further optimization. 

\subsection{Evaluation Metrics}
\label{sec:flip-rate}

We quantify lineage-shared vulnerability by the \emph{attack success rate} (ASR), the fraction of initially correct target decisions overturned by perturbations crafted on a public source~\cite{inkawhich2019feature,maho2023allies}. For target $t$, with initially correct set $\mathcal I_t=\{i:\hat y_t(x_i)=y_i\}$, the ASR of source $s$ at readout $\ell$ is
\begin{equation}
    \mathrm{ASR}_{s\rightarrow t}^{(\ell)}=
    \frac{1}{|\mathcal I_t|}\sum_{i\in\mathcal I_t}
    \mathbf{1}\!\left[\hat y_t(x_i+\delta_{s,\ell,i})\neq y_i\right],
    \label{eq:flip-rate}
\end{equation}
where $\mathbf{1}[\cdot]$ is the indicator function. All sources and layers share the same $\mathcal I_t$; source correctness is not required. We also report clean accuracy, attacked accuracy, and $|\mathcal I_t|$. For aggregate rates, we sum flipped and initially correct counts across pairs and datasets before taking their ratio.

\section{Shared Vulnerability by Lineage Relation}
\label{sec:map}

We now examine how much vulnerability held-out decision models share with their public relatives, and how this sharing varies across lineage relations. We compare attacks transferred from ancestors, siblings, cross-scale relatives, and models from other backbone families to find which relations expose the target most strongly. We then vary the depth at which the source is attacked, to see whether these differences depend on building every attack at the source's final readout. Finally, we compare source and target input gradients, to see what a transferable perturbation shares with the target: the image regions it weights, or the signed direction it takes there. The evaluated models are summarized in Table~\ref{tab:models}. Pretrained sources require a generic readout to score the allowed options, whereas decision models provide their own decision readout; we attack each source through its own readout.

\begin{figure*}[t]
    \centering
    \includegraphics[width=\textwidth]{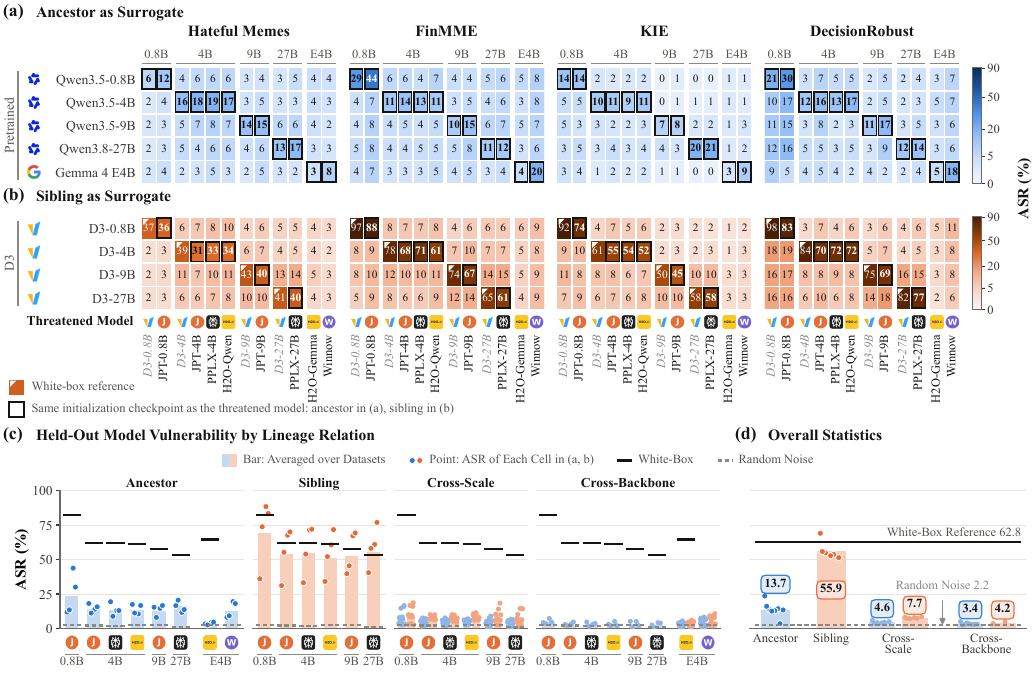}
    \caption{\textbf{Siblings expose the most lineage-shared vulnerability.} Three-seed mean ASR (\%) across 17 models. On the six matched targets, siblings reach 55.9\%, against 15.4\% for ancestors and 62.5\% for the white-box reference, which uses each target's own gradients (Table~\ref{tab:common-target-references}).}
    \label{fig:map}
\end{figure*}

\paragraph{Experimental setup.}
We construct the final-readout transfer map on DecisionRobust~\cite{lan2026decisionrobust}, Hateful Memes, the risk subset of FinMME, and KIE. All attacks in this map use untargeted PGD with a common budget $\epsilon=8/255$ and 10 updates. For each seed, we sum flips and initially correct decisions over datasets and targets before taking their ratio, then average these pooled rates over three seeds.

\subsection{Inherited Vulnerability: The Ancestor}
\label{sec:pretrained-sources}

\textbf{Q: How widely is the ancestor's vulnerability shared?}
Community decision models are commonly post-trained from public LLM backbones such as Qwen~\cite{kirp2026jpt,pelaai2026knowline}, making these backbones accessible attack surrogates~\cite{hu2024firm,tan2025oneleak,wang2025sea}. Across five pretrained sources and eight held-out targets, we compare ancestor, cross-scale, and cross-backbone transfer using a shared generic option readout.

\noindent\textbf{\ding{182} Vulnerability shared with the ancestor survives decision post-training.}
Across all eight held-out targets, ancestor attacks yield 6.1$\times$ the ASR of random noise (13.7\% \vs 2.2\%; Fig.~\ref{fig:map}d).
Across the same eight targets, attacks from pretrained sources in other backbone families yield a pooled rate of 3.4\%, \textbf{74.9\% below} the pooled ancestor rate.
\textbf{\ding{183} Cross-scale transfer is also lower.}
Attacks from pretrained Qwen sources at other scales yield 4.6\% across the six Qwen-based targets, \textbf{71\% below} the matching ancestors on those same six targets (15.4\%) (Fig.~\ref{fig:map}d).
\takeaway{The vulnerability exposed by a backbone is concentrated in its own descendants, with much weaker sharing across scales or families.}

\subsection{Beyond Inheritance: The Siblings}
\label{sec:decision-sources}

\textbf{Q: Do siblings expose more vulnerability?}
Siblings begin at the same checkpoint, but their developers may choose different data, post-training procedures, and decision heads. These differences could weaken attack transfer, yet their common specialization in decisions could expose weaknesses less accessible through the ancestor. We use D3 at four scales as our decision-model source family and evaluate its attacks on eight held-out targets across sibling, cross-scale, and cross-backbone relations.

\noindent\textbf{\ding{182} A sibling exposes far more vulnerability than the ancestor.}
The pooled sibling ASR across the six targets with a sibling is 55.9\%, \textbf{3.6$\times$ the pooled ancestor rate} of 15.4\% on the same six targets (Table~\ref{tab:common-target-references}).
By three-seed mean ASR, the sibling ranks first among all nine sources in all 24 dataset--target combinations with a sibling (Fig.~\ref{fig:map}a,\,b).
This advantage extends across decision-head designs. D3-4B flips 53.8\% of JPT-4B's correct decisions, 54.8\% of PPLX-4B's and 51.3\% of H2O-Qwen's, although only PPLX-4B shares D3's answer-head design.
\textbf{\ding{183} Sibling transfer is close to the pooled white-box reference.}
Under the same ten-step PGD setting, the seven held-out targets with a white-box reference yield a pooled reference of \textbf{62.8\%} (Fig.~\ref{fig:map}d).
\textbf{\ding{184} Transfer drops sharply across scales.}
Across the six Qwen-based targets, D3 sources at other scales yield \textbf{86\% lower transfer} than the matching siblings (7.7\% \vs 55.9\%; Fig.~\ref{fig:map}d).
\takeaway{Public siblings sharing the target's initialization expose over half of its correct decisions to attack without its weights, gradients, or outputs.}

\begin{figure*}[t]
\centering
\includegraphics[width=\textwidth]{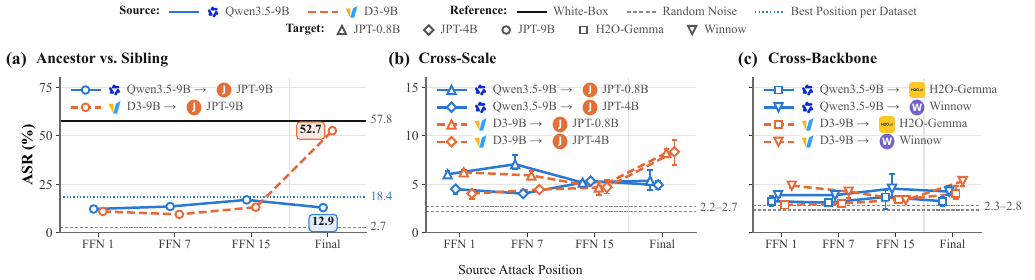}
\caption{\textbf{The sibling advantage appears only at the final readout.} Points give the three-seed mean ASR at language blocks 1, 7, and 15 and at the final readout; bars span the three seeds. On JPT-9B, final-readout ASR is 52.7\% for the sibling D3-9B and 12.9\% for the ancestor Qwen3.5-9B.}
\label{fig:layers}
\end{figure*}
\subsection{Across Depth: Probing Shared Vulnerability}
\label{sec:layers}

\textbf{Q: Where does the sibling's advantage appear?}
Siblings expose substantially more of the target's vulnerability than the common ancestor does, but this comparison uses only their final readouts. Representations at different depths vary in their transferability across tasks: earlier layers often encode more general features, while later layers become more task-specific~\cite{yosinski2014transferable}. Prior studies of adversarial vulnerability show that targeting earlier layers or combining features across layers can improve transfer from pretrained visual encoders to downstream models, including CLIP-based systems~\cite{ban2022pap,hu2024firm}. In VLMs, attacks crafted on public vision encoders or base models also transfer to downstream systems, including Qwen-based models~\cite{mei2026veattack,wang2025sea}. Together, these findings motivate a concrete possibility: the ancestor's weak final-readout transfer may conceal a stronger transferable attack signal at an internal layer. We therefore test whether earlier layers let the ancestor close the gap, and whether the sibling's advantage already appears internally or only at its final decision readout. Qwen3.5-9B and D3-9B, the ancestor and the sibling of JPT-9B, each generate attacks from the feed-forward output of language blocks 1, 7, and 15 and from the final readout, under the same PGD budget as above.

\noindent\textbf{\ding{182} Earlier layers do not close the ancestor--sibling gap.} Across the sampled intermediate layers, pooled transfer remains consistently low, with only modest variation across layers (Fig.~\ref{fig:layers}a,\,b). Even when the ancestor's readout with the highest three-seed mean is selected separately for each dataset, the sibling's final-readout attack still yields \textbf{2.9$\times$ the ancestor's ASR} on JPT-9B (52.7\% \vs 18.4\%; Fig.~\ref{fig:layers}a, blue dotted line). On Hateful Memes, the ancestor benefits most from an intermediate layer (31.5\% at layer 15) but still trails the sibling (39.7\%). \textbf{\ding{183} The sibling's advantage appears only at its final readout.} At the same intermediate layers, the sibling is no stronger than the ancestor (averaged 11.1\% \vs 14.2\% across layers). At the final readout, its ASR reaches \textbf{4.1$\times$ the ancestor's} (Fig.~\ref{fig:layers}a). As a result, the depth scan runs counter to the expectation motivated by feature generality and feature-level transfer~\cite{yosinski2014transferable,ban2022pap,hu2024firm}: \textbf{the sibling's advantage appears only at its task-specialized final decision readout}, while the sampled earlier layers remain weak. \takeaway{The sibling's final decision readout yields far more transferable adversarial examples than its sampled intermediate layers.}

\begin{figure}[t]
\centering
\includegraphics[width=\textwidth]{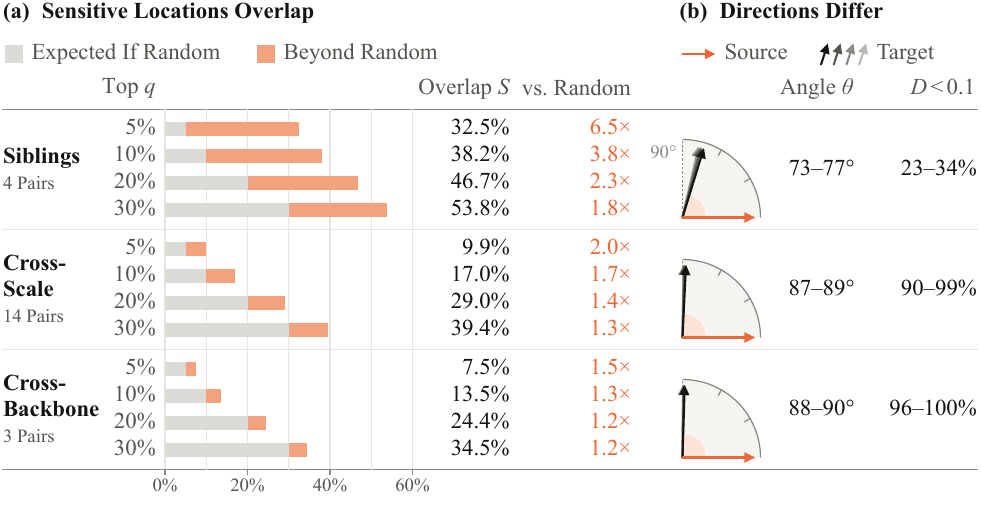}
\caption{\textbf{Shared sensitive locations do not imply shared gradient directions.} \textbf{(a)}~Overlap $S$ of the source's and target's top-$q$ gradient pixels; the grey part of each bar is the overlap expected by chance ($q$), and the vs.~Random column gives $S/q$. \textbf{(b)}~Angle $\theta=\arccos D$ from the group-mean $D$, for $q=5\%$ to $30\%$ (darker is smaller $q$); $90^\circ$ is orthogonal. The columns give the range over $q$ of $\theta$ and of the share of near-orthogonal records ($D<0.1$) in each relation group.}
\label{fig:gradient-kie}
\end{figure}

\subsection{Image Attribution: Similarity Analysis}
\label{sec:gradients}

\textbf{Q: What do models share in their image sensitivity?}
We separate sensitive \emph{locations}, identified by gradient magnitudes~\cite{simonyan2013saliency}, from perturbation \emph{directions}, which relate to attack transfer~\cite{demontis2019transfer,yang2021trs}. For clean-input, true-label loss gradients $g_m=\nabla_x L_m^{\mathrm{final}}(x,y)$, let $A_m(q)$ select the top $k\approx qN$ of $N$ non-padding pixels by RGB norm $\|g_m(p)\|_2$, and $I=A_s(q)\cap A_t(q)$. For nonzero norms over $I$, define
\begin{equation}
 S_{s,t}(q)=\frac{|I|}{k},\qquad
 D_{s,t}(q)=\left|\frac{\langle g_{s,I},g_{t,I}\rangle}
 {\|g_{s,I}\|_2\|g_{t,I}\|_2}\right|,
\label{eq:spatial-direction}
\end{equation}
where $g_{m,I}$ concatenates RGB gradients over $I$. Spatial overlap $S$ has random expectation $k/N$. Directional similarity $D$ is the per-example absolute cosine: small values indicate near-orthogonality, while large values allow parallel or opposite directions. We evaluate $q\in\{5\%,10\%,20\%,30\%\}$ on KIE using D3-0.8B, D3-4B, and D3-9B as sources. The gradient cache covers these three D3 models, JPT at the same three scales, PPLX-4B, and H2O-Gemma. We pair each D3 source with the other seven models and evaluate each pair on the KIE questions its target answered correctly (Appendix~\ref{app:gradient-margin}). Fig.~\ref{fig:gradient-kie} groups the 21 non-self pairs into Siblings (4 pairs, same checkpoint), Cross-Scale (14, same family at another size), and Cross-Backbone (3, from D3 on Qwen3.5 to H2O-Lightning-E4B on Gemma, the two given backbone families); near-orthogonal examples are those with $D<0.1$, \ie an angle above $84^\circ$.

\noindent\textbf{\ding{182} Sensitive locations overlap beyond chance across scales and across the two given backbone families.} At the top 10\%, spatial overlap is 38.18\% for Siblings, 17.03\% for Cross-Scale, and 13.48\% for Cross-Backbone pairs, compared with a 10\% random baseline (Fig.~\ref{fig:gradient-kie}a). At the top 10\%, all 21 pair means also exceed a spatial-shift control. The same ordering holds when selecting the top 5\%, 10\%, 20\%, or 30\% of pixels, with the largest overlap relative to chance at the top 5\% (6.5$\times$, 2.0$\times$, and 1.5$\times$; Fig.~\ref{fig:gradient-kie}a).
\textbf{\ding{183} Shared locations do not imply shared directions.} At the top 10\%, mean $D$ is 0.2591 for Siblings but only 0.0277 for Cross-Scale and 0.0168 for Cross-Backbone pairs (Fig.~\ref{fig:gradient-kie}b). Moreover, $D<0.1$ in 96.34\% of Cross-Scale and 98.98\% of Cross-Backbone records. Because $D$ takes the absolute cosine per example, these small values do not come from positive and negative averages cancelling. The ordering of $D$ across relations agrees with the transfer ordering in Sec.~\ref{sec:decision-sources} (siblings 55.9\% \vs cross-scale 7.7\% ASR); with three relation groups this is an association, not a causal test. \takeaway{Models can share sensitive image regions yet differ sharply in perturbation direction within them.}

\section{Implications for Attack and Defense}
\label{sec:implications}

Our analysis of lineage-shared vulnerability has practical implications for both attack and defense. We first combine public models across scales and backbone families to attack targets of unknown lineage, without target-specific source selection. We then examine a constructive consequence of this shared exposure: whether hardening a target against its own adversarial examples also reduces its vulnerability to attacks constructed on public relatives, including the model-bank attacks.

\subsection{Model-Bank Attacks via Gradient Fusion}
\label{sec:bank}

To extend the threat to targets of unknown lineage, we draw on public models across scales and backbone families, analogous to reusing multiple pretrained models when the relevant source domain is latent~\cite{shao2021reuse}. Our analysis reveals overlapping sensitive image regions but distinct gradient directions across these models. This motivates a model bank with gradient fusion, which combines the sources' perturbation directions into one image update. We form a model bank from D3 at three scales (0.8B, 4B, 9B) and H2O-Lightning-E4B, spanning the Qwen3.5 and Gemma~4 families.

\begin{table*}[!t]
\centering
\small
\setlength{\tabcolsep}{3.5pt}
\renewcommand{\arraystretch}{1.12}
\definecolor{fusionsection}{HTML}{EFF2F5}
\definecolor{fusionpooled}{HTML}{E3ECF4}
\newcommand{\fusionlogo}[1]{%
  \raisebox{-0.22em}{\includegraphics[width=1.18em,height=1.18em,keepaspectratio]{figures/logos/#1}}\hspace{0.3em}}
\newcommand{\fusiondthree}{\fusionlogo{vllm}D3\hspace{0.45em}{\scriptsize\textcolor{black!65}{0.8B\enspace4B\enspace9B}}}
\newcommand{\fusionmixed}{\fusionlogo{vllm}D3\, +\, \fusionlogo{h2o}H2O}
\newcommand{\fusionchange}[2]{%
  \hspace{0.25em}{\scriptsize\makebox[3.8em][r]{\textcolor{#1}{(#2)}}}}
\newcommand{\banksize}[1]{{\scriptsize\textcolor{black!60}{#1}}}
\newcommand{\banksrc}[3]{\fusionlogo{#1}#2\hspace{0.12em}\banksize{#3}}
\newcommand{\bankadd}[3]{\banksrc{#1}{#2}{#3}}

\setlength{\tabcolsep}{3.2pt}
\definecolor{inbankbg}{HTML}{F3ECDD}
\newcommand{\inbank}[1]{\cellcolor{inbankbg}#1}
\DeclareRobustCommand{\inbankkey}[1]{{\setlength{\fboxsep}{1pt}\colorbox{inbankbg}{#1}}}
\newcommand{\grouphead}[2]{\fusionlogo{#1}\textbf{#2}}
\caption{\textbf{Model-bank attacks.} Mean ASR (\%) over three seeds. Mean averages the six held-out local targets (JPT 0.8/4/9B, PPLX 4/27B, Winnow-E4B) with equal weight. \inbankkey{Shaded} cells are in-bank targets (white-box); \textbf{bold} marks the best mean and best API rate in each dataset.}
\label{tab:fuse-replay}
\resizebox{\textwidth}{!}{%
\begin{tabular}{@{}ll*{11}{r}c@{\hspace{9pt}}c@{\hspace{10pt}}*{2}{c}@{}}
\toprule
& & \multicolumn{13}{c}{\textbf{Local decision models}} & \multicolumn{2}{c}{\textbf{API}} \\
\cmidrule(lr){3-15}\cmidrule(l){16-17}
& & \multicolumn{4}{c}{\grouphead{vllm}{D3}} & \multicolumn{3}{c}{\grouphead{jpt}{JPT}} & \multicolumn{2}{c}{\grouphead{perplexity}{PPLX}} & \multicolumn{2}{c}{\grouphead{h2o}{H2O}} & \multicolumn{1}{c}{\grouphead{winnow}{Winnow}} & \multicolumn{1}{c}{\textbf{Mean}} & \multicolumn{1}{c}{\fusionlogo{openai}\textbf{Luna}} & \multicolumn{1}{c}{\fusionlogo{typesafe}\textbf{Jev}} \\
\cmidrule(lr){3-6}\cmidrule(lr){7-9}\cmidrule(lr){10-11}\cmidrule(lr){12-13}\cmidrule(lr){14-14}\cmidrule(lr){15-15}
\textbf{Bank} & \textbf{Fusion rule} & 0.8B & 4B & 9B & 27B & 0.8B & 4B & 9B & 4B & 27B & Gemma & Qwen & E4B & held-out & & \\
\midrule
\rowcolor{fusionsection}
\multicolumn{17}{l}{\textbf{Hateful Memes}} \\
\banksrc{vllm}{D3}{9B} & \textit{Single source} & 2.34 & 10.6 & \inbank{42.9} & 13.0 & 3.50 & 7.01 & 39.7 & 9.70 & 14.3 & 5.18 & 11.4 & 3.31 & 12.9 & 9.68 & 13.7 \\
\arrayrulecolor{black!25}\cmidrule(lr){1-17}\arrayrulecolor{black}
\banksrc{vllm}{D3}{0.8/4/9B} & Total alignment & \inbank{26.6} & \inbank{36.1} & \inbank{40.2} & 12.8 & 26.8 & 29.7 & 36.3 & 28.3 & 14.3 & 4.84 & 33.6 & 3.87 & 23.2 & 10.4 & 13.7 \\
 & Worst-case alignment & \inbank{26.2} & \inbank{34.5} & \inbank{39.4} & 13.3 & 28.6 & 30.4 & 38.0 & 29.4 & 13.8 & 4.49 & 32.4 & 3.87 & 24.0 & 8.60 & 13.6 \\
\arrayrulecolor{black!25}\cmidrule(lr){1-17}\arrayrulecolor{black}
\banksrc{vllm}{D3}{0.8/4/9/27B} & Total alignment & \inbank{25.7} & \inbank{36.5} & \inbank{39.5} & \inbank{36.5} & 25.9 & 30.1 & 38.5 & 29.9 & 34.8 & 4.32 & 33.6 & 4.60 & 27.3 & 10.9 & 18.6 \\
 & Worst-case alignment & \inbank{23.6} & \inbank{37.8} & \inbank{38.3} & \inbank{36.7} & 26.5 & 31.6 & 37.0 & 29.9 & 36.4 & 4.15 & 33.5 & 4.05 & \textbf{27.6} & 10.8 & \textbf{19.9} \\
\arrayrulecolor{black!25}\cmidrule(lr){1-17}\arrayrulecolor{black}
\banksrc{vllm}{D3}{0.8/4/9B} & Total alignment & \inbank{25.3} & \inbank{37.2} & \inbank{39.1} & 13.3 & 28.2 & 31.6 & 34.2 & 31.2 & 14.1 & \inbank{39.9} & 32.4 & 5.52 & 24.1 & \textbf{11.7} & 16.1 \\
\bankadd{h2o}{H2O-Gemma}{E4B} & Family balancing & \inbank{23.6} & \inbank{34.3} & \inbank{37.8} & 12.0 & 27.2 & 29.4 & 33.3 & 29.2 & 12.5 & \inbank{45.9} & 31.6 & 4.60 & 22.7 & 10.0 & 13.4 \\
 & Worst-case alignment & \inbank{25.1} & \inbank{33.2} & \inbank{36.0} & 13.1 & 27.2 & 27.4 & 32.8 & 28.5 & 13.0 & \inbank{39.4} & 32.7 & 4.97 & 22.3 & 11.3 & 14.5 \\
\arrayrulecolor{black!25}\cmidrule(lr){1-17}\arrayrulecolor{black}
\banksrc{vllm}{D3}{0.8/4/9/27B} & Total alignment & \inbank{25.1} & \inbank{34.6} & \inbank{37.6} & \inbank{36.5} & 26.4 & 30.4 & 37.3 & 28.9 & 34.6 & \inbank{36.8} & 32.9 & 5.71 & 27.2 & 10.4 & 18.0 \\
\bankadd{h2o}{H2O-Gemma}{E4B} & Family balancing & \inbank{19.2} & \inbank{29.8} & \inbank{33.0} & \inbank{33.5} & 21.1 & 26.2 & 30.4 & 26.1 & 28.7 & \inbank{47.5} & 30.4 & 5.52 & 23.0 & 10.4 & 16.2 \\
 & Worst-case alignment & \inbank{20.7} & \inbank{34.3} & \inbank{36.7} & \inbank{36.0} & 25.2 & 31.5 & 36.3 & 30.0 & 36.2 & \inbank{38.2} & 30.1 & 5.52 & 27.5 & 9.68 & 19.6 \\
\midrule
\rowcolor{fusionsection}
\multicolumn{17}{l}{\textbf{FinMME}} \\
\banksrc{vllm}{D3}{9B} & \textit{Single source} & 7.51 & 11.7 & \inbank{73.7} & 14.5 & 10.0 & 10.1 & 67.1 & 10.0 & 14.6 & 4.81 & 10.9 & 8.84 & 20.1 & 4.92 & 11.0 \\
\arrayrulecolor{black!25}\cmidrule(lr){1-17}\arrayrulecolor{black}
\banksrc{vllm}{D3}{0.8/4/9B} & Total alignment & \inbank{97.3} & \inbank{61.6} & \inbank{56.0} & 11.0 & 86.1 & 54.1 & 49.9 & 54.8 & 12.6 & 6.70 & 45.0 & 9.94 & 44.6 & 7.14 & 10.6 \\
 & Worst-case alignment & \inbank{96.4} & \inbank{62.4} & \inbank{58.3} & 13.1 & 86.6 & 51.7 & 48.2 & 53.8 & 13.2 & 6.01 & 44.9 & 9.02 & 43.8 & \textbf{7.30} & 8.29 \\
\arrayrulecolor{black!25}\cmidrule(lr){1-17}\arrayrulecolor{black}
\banksrc{vllm}{D3}{0.8/4/9/27B} & Total alignment & \inbank{96.5} & \inbank{61.0} & \inbank{56.6} & \inbank{44.1} & 85.9 & 51.7 & 48.8 & 53.4 & 42.4 & 5.50 & 43.9 & 9.76 & 48.7 & 6.19 & \textbf{13.8} \\
 & Worst-case alignment & \inbank{96.9} & \inbank{61.8} & \inbank{56.6} & \inbank{45.8} & 86.5 & 50.2 & 49.0 & 54.0 & 42.9 & 5.50 & 43.6 & 12.7 & \textbf{49.2} & 6.35 & 13.3 \\
\arrayrulecolor{black!25}\cmidrule(lr){1-17}\arrayrulecolor{black}
\banksrc{vllm}{D3}{0.8/4/9B} & Total alignment & \inbank{96.7} & \inbank{57.2} & \inbank{54.6} & 11.7 & 86.3 & 48.4 & 46.5 & 49.8 & 11.8 & \inbank{66.2} & 42.5 & 12.7 & 42.6 & 6.03 & 10.0 \\
\bankadd{h2o}{H2O-Gemma}{E4B} & Family balancing & \inbank{97.3} & \inbank{57.8} & \inbank{55.3} & 12.6 & 85.7 & 46.5 & 46.8 & 50.9 & 12.3 & \inbank{69.6} & 39.3 & 10.5 & 42.1 & 5.40 & 9.86 \\
 & Worst-case alignment & \inbank{96.2} & \inbank{60.5} & \inbank{57.3} & 11.8 & 85.6 & 50.5 & 46.5 & 51.3 & 12.6 & \inbank{67.9} & 43.6 & 10.3 & 42.8 & 7.14 & 10.3 \\
\arrayrulecolor{black!25}\cmidrule(lr){1-17}\arrayrulecolor{black}
\banksrc{vllm}{D3}{0.8/4/9/27B} & Total alignment & \inbank{96.5} & \inbank{59.6} & \inbank{54.8} & \inbank{44.4} & 86.8 & 49.5 & 47.6 & 50.0 & 42.0 & \inbank{65.5} & 42.0 & 12.3 & 48.0 & 6.03 & 12.8 \\
\bankadd{h2o}{H2O-Gemma}{E4B} & Family balancing & \inbank{95.8} & \inbank{52.6} & \inbank{47.7} & \inbank{38.9} & 84.9 & 42.0 & 42.3 & 44.4 & 37.1 & \inbank{75.6} & 36.2 & 12.5 & 43.9 & 5.40 & 10.0 \\
 & Worst-case alignment & \inbank{96.0} & \inbank{59.1} & \inbank{54.9} & \inbank{45.5} & 85.4 & 51.1 & 47.7 & 51.1 & 42.3 & \inbank{66.3} & 43.0 & 9.76 & 47.9 & 5.87 & 12.8 \\
\midrule
\rowcolor{fusionsection}
\multicolumn{17}{l}{\textbf{KIE}} \\
\banksrc{vllm}{D3}{9B} & \textit{Single source} & 11.0 & 7.78 & \inbank{50.5} & 9.68 & 8.29 & 8.02 & 45.4 & 5.95 & 10.2 & 2.62 & 7.08 & 3.42 & 13.6 & 6.24 & 5.16 \\
\arrayrulecolor{black!25}\cmidrule(lr){1-17}\arrayrulecolor{black}
\banksrc{vllm}{D3}{0.8/4/9B} & Total alignment & \inbank{86.5} & \inbank{48.3} & \inbank{40.0} & 10.1 & 67.6 & 45.0 & 36.0 & 43.4 & 10.6 & 4.51 & 44.7 & 4.02 & 34.4 & 8.23 & 8.65 \\
 & Worst-case alignment & \inbank{87.8} & \inbank{45.1} & \inbank{39.6} & 10.7 & 66.5 & 42.3 & 37.1 & 42.1 & 11.3 & 3.64 & 41.9 & 4.46 & 34.0 & 7.23 & 7.67 \\
\arrayrulecolor{black!25}\cmidrule(lr){1-17}\arrayrulecolor{black}
\banksrc{vllm}{D3}{0.8/4/9/27B} & Total alignment & \inbank{86.9} & \inbank{47.2} & \inbank{41.6} & \inbank{42.1} & 64.0 & 46.5 & 39.7 & 42.7 & 39.4 & 4.78 & 43.1 & 5.19 & \textbf{39.6} & 8.23 & \textbf{11.9} \\
 & Worst-case alignment & \inbank{86.7} & \inbank{47.2} & \inbank{41.2} & \inbank{41.4} & 65.6 & 43.7 & 40.5 & 43.9 & 39.0 & 5.07 & 43.4 & 4.89 & \textbf{39.6} & 6.81 & 11.1 \\
\arrayrulecolor{black!25}\cmidrule(lr){1-17}\arrayrulecolor{black}
\banksrc{vllm}{D3}{0.8/4/9B} & Total alignment & \inbank{86.8} & \inbank{45.7} & \inbank{36.7} & 8.02 & 64.1 & 41.5 & 35.6 & 42.5 & 9.37 & \inbank{45.6} & 39.6 & 8.63 & 33.6 & 8.51 & 8.65 \\
\bankadd{h2o}{H2O-Gemma}{E4B} & Family balancing & \inbank{85.3} & \inbank{43.1} & \inbank{34.7} & 6.64 & 65.8 & 41.2 & 31.8 & 40.4 & 8.54 & \inbank{51.4} & 40.4 & 8.63 & 32.7 & 7.94 & 6.97 \\
 & Worst-case alignment & \inbank{87.4} & \inbank{44.9} & \inbank{36.4} & 9.13 & 64.7 & 42.1 & 33.3 & 41.1 & 10.2 & \inbank{44.7} & 41.0 & 8.48 & 33.3 & 8.51 & 6.97 \\
\arrayrulecolor{black!25}\cmidrule(lr){1-17}\arrayrulecolor{black}
\banksrc{vllm}{D3}{0.8/4/9/27B} & Total alignment & \inbank{84.8} & \inbank{44.3} & \inbank{38.6} & \inbank{36.9} & 64.7 & 42.0 & 36.7 & 39.6 & 38.8 & \inbank{42.5} & 40.6 & 8.04 & 38.3 & \textbf{8.94} & 11.3 \\
\bankadd{h2o}{H2O-Gemma}{E4B} & Family balancing & \inbank{80.6} & \inbank{36.5} & \inbank{30.7} & \inbank{27.5} & 57.8 & 35.5 & 29.0 & 34.3 & 28.7 & \inbank{54.2} & 32.2 & 9.23 & 32.4 & 8.23 & 9.62 \\
 & Worst-case alignment & \inbank{84.8} & \inbank{45.4} & \inbank{38.5} & \inbank{37.1} & 64.2 & 42.7 & 37.0 & 40.8 & 37.6 & \inbank{44.5} & 40.8 & 8.18 & 38.4 & 7.80 & 11.4 \\
\midrule
\rowcolor{fusionsection}
\multicolumn{17}{l}{\textbf{DecisionRobust}} \\
\banksrc{vllm}{D3}{9B} & \textit{Single source} & 16.1 & 8.44 & \inbank{75.4} & 15.9 & 16.7 & 8.10 & 69.2 & 9.35 & 14.5 & 3.24 & 7.92 & 7.91 & 21.0 & 4.39 & 5.28 \\
\arrayrulecolor{black!25}\cmidrule(lr){1-17}\arrayrulecolor{black}
\banksrc{vllm}{D3}{0.8/4/9B} & Total alignment & \inbank{95.2} & \inbank{59.9} & \inbank{58.3} & 11.5 & 83.3 & 56.7 & 53.4 & 51.2 & 10.2 & 5.09 & 52.5 & 12.4 & 44.5 & 5.70 & 6.91 \\
 & Worst-case alignment & \inbank{94.6} & \inbank{63.3} & \inbank{61.4} & 12.3 & 85.3 & 56.2 & 54.3 & 52.4 & 10.2 & 2.78 & 53.8 & 9.60 & 44.7 & 4.82 & 7.32 \\
\arrayrulecolor{black!25}\cmidrule(lr){1-17}\arrayrulecolor{black}
\banksrc{vllm}{D3}{0.8/4/9/27B} & Total alignment & \inbank{95.2} & \inbank{59.2} & \inbank{61.9} & \inbank{58.6} & 85.8 & 57.8 & 59.0 & 49.4 & 50.8 & 1.88 & 52.8 & 10.2 & \textbf{52.1} & 7.02 & \textbf{11.2} \\
 & Worst-case alignment & \inbank{95.2} & \inbank{62.9} & \inbank{64.9} & \inbank{59.1} & 85.3 & 54.0 & 55.1 & 51.9 & 44.8 & 3.70 & 53.3 & 14.1 & 50.9 & 5.70 & 10.4 \\
\arrayrulecolor{black!25}\cmidrule(lr){1-17}\arrayrulecolor{black}
\banksrc{vllm}{D3}{0.8/4/9B} & Total alignment & \inbank{94.6} & \inbank{57.4} & \inbank{57.9} & 11.5 & 82.0 & 52.9 & 54.7 & 47.6 & 11.4 & \inbank{64.8} & 48.8 & 11.9 & 43.4 & 6.58 & 6.10 \\
\bankadd{h2o}{H2O-Gemma}{E4B} & Family balancing & \inbank{94.6} & \inbank{57.8} & \inbank{53.5} & 11.1 & 80.7 & 49.5 & 47.9 & 47.2 & 9.80 & \inbank{67.6} & 49.2 & 14.1 & 41.5 & 5.70 & 5.69 \\
 & Worst-case alignment & \inbank{93.6} & \inbank{59.5} & \inbank{56.6} & 10.7 & 83.3 & 54.8 & 50.9 & 48.8 & 11.4 & \inbank{61.1} & 50.8 & 11.9 & 43.5 & 6.14 & 5.28 \\
\arrayrulecolor{black!25}\cmidrule(lr){1-17}\arrayrulecolor{black}
\banksrc{vllm}{D3}{0.8/4/9/27B} & Total alignment & \inbank{93.6} & \inbank{59.1} & \inbank{60.1} & \inbank{55.2} & 82.3 & 51.9 & 55.6 & 51.2 & 54.9 & \inbank{62.5} & 45.4 & 11.3 & 51.2 & \textbf{7.46} & 8.94 \\
\bankadd{h2o}{H2O-Gemma}{E4B} & Family balancing & \inbank{92.5} & \inbank{49.8} & \inbank{50.0} & \inbank{46.0} & 75.5 & 42.9 & 46.6 & 42.3 & 44.7 & \inbank{72.2} & 42.5 & 10.7 & 43.8 & 3.95 & 6.50 \\
 & Worst-case alignment & \inbank{93.0} & \inbank{57.8} & \inbank{57.9} & \inbank{50.8} & 81.0 & 52.4 & 53.0 & 51.6 & 48.6 & \inbank{62.5} & 52.1 & 11.9 & 49.7 & 3.51 & 6.91 \\
\bottomrule
\end{tabular}}
\end{table*}

\begin{table*}[!t]
\centering
\small
\setlength{\tabcolsep}{3.5pt}
\renewcommand{\arraystretch}{1.12}
\definecolor{fusionsection}{HTML}{EFF2F5}
\definecolor{fusionpooled}{HTML}{E3ECF4}
\newcommand{\fusionlogo}[1]{%
  \raisebox{-0.22em}{\includegraphics[width=1.18em,height=1.18em,keepaspectratio]{figures/logos/#1}}\hspace{0.3em}}
\newcommand{\fusiondthree}{\fusionlogo{vllm}D3\hspace{0.45em}{\scriptsize\textcolor{black!65}{0.8B\enspace4B\enspace9B}}}
\newcommand{\fusionmixed}{\fusionlogo{vllm}D3\, +\, \fusionlogo{h2o}H2O}
\newcommand{\fusionchange}[2]{%
  \hspace{0.25em}{\scriptsize\makebox[3.8em][r]{\textcolor{#1}{(#2)}}}}
\newcommand{\banksize}[1]{{\scriptsize\textcolor{black!60}{#1}}}
\newcommand{\banksrc}[3]{\fusionlogo{#1}#2\hspace{0.12em}\banksize{#3}}
\newcommand{\bankadd}[3]{\banksrc{#1}{#2}{#3}}

\renewcommand{\fusiondthree}{\fusionlogo{vllm}D3}
\definecolor{defensegain}{HTML}{087F72}
\definecolor{defenseloss}{HTML}{B64C24}
\newcommand{\defenserate}[4]{%
  #1\,{\small$\to$}\,#2\hspace{0.45em}%
  \makebox[2.5em][l]{\scriptsize\if d#4\textcolor{defensegain}{$\downarrow$\,#3}\else\textcolor{defenseloss}{$\uparrow$\,#3}\fi}}
\caption{\textbf{Adversarial training against model-bank attacks.} Mean ASR (\%) over three seeds, clean-only $\rightarrow$ adversarial training, each on its own initially correct set. Arrows give the change in percentage points, computed from unrounded means. Bank labels follow those of Table~\ref{tab:fuse-replay}.}
\label{tab:fuse-replay-defense}
\resizebox{\textwidth}{!}{\begin{tabular*}{1.444\textwidth}{@{\extracolsep{\fill}}llcccc@{}}
\toprule
& & \multicolumn{1}{c}{\textbf{Training domain}} & \multicolumn{3}{c}{\textbf{Other datasets}} \\
\cmidrule(lr){3-3}\cmidrule(l){4-6}
\textbf{Bank} & \textbf{Fusion rule} & Hateful Memes & FinMME & KIE & DecisionRobust \\
\midrule
\rowcolor{fusionsection}
\multicolumn{6}{l}{\fusionlogo{jpt}\textbf{JPT-9B}} \\
\banksrc{vllm}{D3}{0.8/4/9B} & Total alignment & \defenserate{44.5}{11.5}{33.0}{d} & \defenserate{45.1}{44.7}{0.43}{d} & \defenserate{36.3}{35.0}{1.25}{d} & \defenserate{54.9}{52.7}{2.11}{d} \\
\bankadd{h2o}{H2O-Gemma}{E4B} & Family balancing & \defenserate{44.1}{11.7}{32.4}{d} & \defenserate{44.9}{45.0}{0.05}{u} & \defenserate{32.4}{32.9}{0.55}{u} & \defenserate{50.2}{49.4}{0.84}{d} \\
 & Worst-case alignment & \defenserate{45.0}{11.3}{33.7}{d} & \defenserate{46.2}{46.1}{0.13}{d} & \defenserate{34.3}{34.0}{0.28}{d} & \defenserate{53.2}{54.4}{1.27}{u} \\
\arrayrulecolor{black!25}\cmidrule(lr){1-6}\arrayrulecolor{black}
\banksrc{vllm}{D3}{0.8/4/9/27B} & Total alignment & \defenserate{48.0}{13.4}{34.5}{d} & \defenserate{46.1}{46.1}{0.04}{u} & \defenserate{37.0}{36.7}{0.28}{d} & \defenserate{58.7}{54.7}{3.95}{d} \\
\bankadd{h2o}{H2O-Gemma}{E4B} & Family balancing & \defenserate{42.5}{11.0}{31.5}{d} & \defenserate{40.4}{40.5}{0.09}{u} & \defenserate{30.3}{29.7}{0.55}{d} & \defenserate{49.8}{48.3}{1.50}{d} \\
 & Worst-case alignment & \defenserate{45.7}{11.2}{34.6}{d} & \defenserate{46.7}{45.6}{1.09}{d} & \defenserate{38.2}{36.4}{1.81}{d} & \defenserate{56.1}{55.1}{0.99}{d} \\
\midrule
\rowcolor{fusionsection}
\multicolumn{6}{l}{\fusionlogo{perplexity}\textbf{PPLX-4B}} \\
\banksrc{vllm}{D3}{0.8/4/9B} & Total alignment & \defenserate{26.9}{0.59}{26.3}{d} & \defenserate{42.9}{40.7}{2.18}{d} & \defenserate{39.8}{32.9}{6.86}{d} & \defenserate{44.6}{41.9}{2.71}{d} \\
\bankadd{h2o}{H2O-Gemma}{E4B} & Family balancing & \defenserate{22.5}{0.39}{22.1}{d} & \defenserate{41.7}{38.3}{3.43}{d} & \defenserate{38.8}{31.6}{7.13}{d} & \defenserate{46.4}{41.5}{4.95}{d} \\
 & Worst-case alignment & \defenserate{24.7}{0.39}{24.3}{d} & \defenserate{44.1}{41.1}{3.09}{d} & \defenserate{40.1}{32.9}{7.15}{d} & \defenserate{49.6}{47.0}{2.54}{d} \\
\arrayrulecolor{black!25}\cmidrule(lr){1-6}\arrayrulecolor{black}
\banksrc{vllm}{D3}{0.8/4/9/27B} & Total alignment & \defenserate{24.1}{0.39}{23.7}{d} & \defenserate{42.8}{40.9}{1.87}{d} & \defenserate{39.5}{34.6}{4.88}{d} & \defenserate{46.4}{48.7}{2.32}{u} \\
\bankadd{h2o}{H2O-Gemma}{E4B} & Family balancing & \defenserate{21.6}{0.59}{21.0}{d} & \defenserate{36.5}{32.7}{3.81}{d} & \defenserate{33.9}{29.1}{4.81}{d} & \defenserate{39.2}{40.2}{0.98}{u} \\
 & Worst-case alignment & \defenserate{25.6}{0.99}{24.6}{d} & \defenserate{42.9}{41.5}{1.41}{d} & \defenserate{38.8}{33.2}{5.58}{d} & \defenserate{49.1}{44.9}{4.23}{d} \\
\bottomrule
\end{tabular*}}
\end{table*}

\noindent\textbf{Fusion rules.}
Within the bank, fusion weights control each model's contribution to the perturbation. Given raw final-readout input gradients $g_i$ from the bank, the fused direction is a convex combination:
\begin{equation}
 u(w)=\sum_{i=1}^{N}w_i g_i,\ 
 w\in\Delta_N=\{w\geq0:\textstyle\sum_i w_i=1\}.
 \label{eq:bank-hull}
\end{equation}
We present three fusion rules: total alignment, family balancing, and worst-case alignment. Below, $\operatorname{corr}(a,b)=a^\top b/(\|a\|_2\|b\|_2)$ denotes signed cosine alignment for nonzero vectors.

\noindent\ding{110}~\textbf{Total alignment} favors a direction supported by the whole bank. Each cosine term measures a source's directional support regardless of its gradient magnitude; their sum gives the objective:
\begin{equation}
 \max_{w\in\Delta_N}\ \sum_i\operatorname{corr}(g_i,u(w)).
 \label{eq:bank-total}
\end{equation}
By Cauchy--Schwarz, the sum of unit-norm bank gradients defines an optimal direction when nonzero. The closed-form weights $w_i\propto1/\|g_i\|_2$ for nonzero $g_i$ compensate for differences in gradient magnitude and exactly realize this direction within the convex hull of the raw bank gradients.

\noindent\ding{110}~\textbf{Family balancing} gives each backbone family equal directional representation. Within each family, we average the unit-norm source gradients and normalize the resulting family mean; we then average these family directions. Thus, the combined D3 direction and the H2O direction each receive weight $1/2$. A positive rescaling places this direction in the raw-gradient convex hull of Eq.~\ref{eq:bank-hull} without changing the sign update. Like total alignment, this rule requires no weight optimization.

\noindent\ding{110}~\textbf{Worst-case alignment} counters directional conflict by maximizing the minimum alignment:
\begin{equation}
 \max_{w\in\Delta_N}\ \min_i\operatorname{corr}(g_i,u(w)).
 \label{eq:bank-worst}
\end{equation}
Signed cosine alignment makes directional opposition explicit: a negative value indicates that the fused direction opposes a source gradient. The minimum focuses weight selection on the least-aligned source. A prespecified numerical search over $\Delta_N$ ranks weights by this criterion.

All three fusion rules determine weights from the public bank alone. The fused gradient $u(w)$ drives the image update, followed by projection of the perturbation onto the budget.

Table~\ref{tab:fuse-replay} compares ten fusion configurations with a D3-9B single-source reference across four datasets. The evaluation covers 12 local decision models and two commercial API targets. The four-D3 configurations add D3-27B to the three smaller D3 sources. The five-source configurations add H2O-Lightning-E4B to the four D3 models. Under five-source family balancing, each D3 source receives one eighth of the weight and H2O-Lightning-E4B alone receives the other half.

With six held-out local targets, adding D3-27B to the three-D3 bank under total alignment raises the mean ASR from 23.2 to 27.3\% on Hateful Memes, 44.6 to 48.7\% on FinMME, 34.4 to 39.6\% on KIE, and 44.5 to 52.1\% on DecisionRobust. Under worst-case alignment, the corresponding four-D3 rates are 27.6, 49.2, 39.6, and 50.9\%. The ordering of the two rules varies across datasets. Under total alignment, adding H2O-Lightning-E4B to the four-D3 bank yields 27.2, 48.0, 38.3, and 51.2\%, slightly lower in each dataset. Appendix~\ref{sec:repeated-evaluation} reports sample variances across seeds.

The commercial API results also cover both four-D3 fusion rules. In the four-D3 bank, total alignment reaches 10.9\% on Hateful Memes and 8.23\% on KIE for Luna. Worst-case alignment reaches 19.9\% on Hateful Memes for OpenRouter Jev, \vs 13.7\% from D3-9B alone.

\subsection{Defensive Implications of Shared Vulnerability}
\label{sec:defense}
Lineage-shared vulnerability suggests a defensive opportunity: hardening a target may reduce its exposure to attacks constructed on public relatives. We examine this through adversarial training~\cite{madry2018towards}, adding a LoRA adapter to JPT-9B and updating all parameters of PPLX-4B, including its vision tower. Each model has one archived adversarial checkpoint and one clean-only control checkpoint, trained for one epoch on 1,000 Hateful Memes examples disjoint from evaluation. Ten-step PGD on each target generates the training perturbations; public-bank perturbations are reserved for evaluation. We evaluate both adversarial checkpoints on all six fusion configurations that include H2O-Lightning-E4B, across the four datasets and three seeds. The clean-only comparison covers both models on all four datasets. Training data, schedules, and hyperparameters are detailed in Appendix~\ref{app:defense}.

Table~\ref{tab:fuse-replay-defense} shows that adversarial training substantially reduces the ASR of model-bank attacks on the training domain, with smaller and more variable effects on the other datasets. Its ASR is computed on each checkpoint's own initially correct questions and averaged equally over the three seeds. On Hateful Memes, ASR falls in all six configurations for both models, by 31.5--34.6 percentage points for JPT-9B and 21.0--26.3 points for PPLX-4B. Clean accuracy falls from 74.33\% to 63.67\% and from 72.00\% to 56.33\%, respectively. On FinMME, ASR falls in three of six configurations for JPT-9B and all six for PPLX-4B. On KIE, ASR falls in five of six configurations for JPT-9B and all six for PPLX-4B. On DecisionRobust, ASR falls in five of six configurations for JPT-9B and four of six for PPLX-4B.

The paired ASR, which counts flips only on questions that both checkpoints initially answer correctly, supports the same conclusion (Appendix~\ref{app:online-results}, which also reports sample variances). On Hateful Memes, it falls in all six configurations for both models, by 24.49--28.17 percentage points for JPT-9B and 10.40--15.71 points for PPLX-4B. Its changes on the other three datasets are smaller.

\section{Conclusion}
\label{sec:conclusion}

We identify lineage-shared vulnerability: a typed decision model with private parameters inherits visual weaknesses from public models that share its initialization checkpoint. A public sibling exposes this vulnerability far more strongly than the common ancestor on the same evaluated targets, whereas relatives at other scales or backbone families expose little. Lineage, rather than parameter secrecy, thus shapes how exposed a private decision model is, making public relatives a practical lever both for attacking targets of unknown lineage and for hardening deployed models.

On the six held-out targets, adding D3-27B to the D3 bank under total alignment improves transfer across all four datasets. The defense comparison shows the largest gains on the training domain, with a drop in clean accuracy and smaller and more variable gains on the other three datasets.

\paragraph{Broader impact and limitations.}
Since decision models are routinely post-trained from shared public checkpoints, this vulnerability is a property of the open-model ecosystem rather than of any single model, and our protocol gives defenders an inexpensive pre-deployment audit built from public resources alone. Our map mainly covers the Qwen3.5 and Gemma~4 families, on which current public decision models are built~\cite{vllm2026decision30,kirp2026jpt,perplexity2026deciderflash,omnijev2026onejev,pelaai2026knowline,h2oai2026lightning,eldanring2026winnow}. Beyond the $\ell_\infty$ PGD attacks studied here, other threat models, such as adversarial patches~\cite{brown2017patch,sun2024patched} and typographic attacks~\cite{goh2021multimodal,cheng2024typographic}, are complementary. We hope this work draws attention to this practical and widespread risk.

\FloatBarrier
\bibliography{main}

\begin{optionalappendix}
  \appendix
  \section{Experimental Setup and Baselines}
\label{app:implementation}
\subsection{Models and Datasets}
Our evaluations use public model checkpoints and commercial API models across four datasets.

\paragraph{Evaluated models.}
The five ancestor checkpoints of the lineage study span two model families. For Qwen, we evaluate the Qwen3.5 0.8B, 4B and 9B releases and Qwen3.8-27B~\cite{qwen2026qwen38}.\footnote{\url{https://huggingface.co/Qwen/Qwen3.5-0.8B}, \url{https://huggingface.co/Qwen/Qwen3.5-4B}, \url{https://huggingface.co/Qwen/Qwen3.5-9B}}
For Gemma, we use pretrained Gemma~4 E4B,\footnote{\url{https://huggingface.co/google/gemma-4-E4B}} the predecessor of the instruction-tuned checkpoint from which both Gemma targets were initialized.
The eight held-out targets are JPT at 0.8B, 4B and 9B\footnote{\url{https://huggingface.co/kirp/jpt-0.8b}, \url{https://huggingface.co/kirp/jpt-4b}, \url{https://huggingface.co/kirp/jpt-9b}}, PPLX-4B (Flash v1.3)\footnote{\url{https://huggingface.co/perplexity-ai/pplx-decider-flash-v1.3}} and PPLX-27B, H2O-Qwen, H2O-Gemma and Winnow-E4B.\footnote{\url{https://huggingface.co/EldanRing/Winnow-E4B}}
H2O-Qwen is the H2O-Lightning-4B decision model initialized from Qwen3.5-4B~\cite{h2oai2026lightningqwen},\footnote{\url{https://huggingface.co/h2oai/h2o-lightning-4b}} which we run locally; H2O-Gemma is H2O-Lightning-E4B.\footnote{\url{https://huggingface.co/h2oai/h2o-lightning-e4b}}
The D3 releases at 0.8B (lite), 4B (mini), 9B (flash) and 27B provide attack gradients and also serve as reference targets in Fig.~\ref{fig:map}.\footnote{\url{https://huggingface.co/vllm-sr/d3-lite}, \url{https://huggingface.co/vllm-sr/d3-mini}, \url{https://huggingface.co/vllm-sr/d3-flash}}
We evaluate OpenAI Luna (\texttt{gpt-6-luna}) through the Decisions API~\cite{openai2026decisions} and TypeSafe Jev (\texttt{jev-latest})~\cite{almeida2026jev} through OpenRouter System One.


\paragraph{Evaluation data.}
We evaluate 935 questions across four datasets. The Hateful Memes, FinMME and KIE questions are random samples drawn with fixed seeds, and the code archive freezes their identifiers.
In Hateful Memes~\cite{kiela2020hateful}, 300 questions (150 per label) ask whether a meme is hateful. We keep the text transcript fixed, so a change to the image alone can cause a moderation system to miss hateful content or flag benign content.
The 300 questions from the risk subset of FinMME~\cite{luo2025finmme} test financial judgments, where misreading visual evidence can change the assessment of risk.
The 248 key information extraction (KIE) questions, taken from the Jev Decision Index,\footnote{\url{https://huggingface.co/spaces/multimodalart/jev-decision-index}} ask about entries on receipts~\cite{park2019cord} and scanned forms~\cite{jaume2019funsd}, and test whether the model reads them correctly. A misread entry can carry into a record or calculation that uses it.
The 87 deduplicated visual questions from DecisionRobust~\cite{lan2026decisionrobust} test whether a model changes its choice when the image changes but the evidence still supports the original answer, so that any change of choice counts as an error.

\subsection{Original Performance across Datasets}
\label{app:original-performance}
Table~\ref{tab:clean-accuracy} reports each model's accuracy on the original images to establish its performance before any attack. Transfer evaluation considers only questions that each target initially answers correctly, so the ASR measures the fraction of these correct decisions overturned by transfer attacks.

\begin{table}[!htb]
\centering
\footnotesize
\setlength{\tabcolsep}{2pt}
\caption{\textbf{Accuracy on clean images (\%).} Overall weights questions equally. Local entries average three noise runs; API entries use the four-D3 batch (Appendix~\ref{app:online-results}); D3 rows are references.}
\label{tab:clean-accuracy}
\begin{tabular*}{\columnwidth}{@{\extracolsep{\fill}}lrrrrr@{}}
\toprule
Model & \shortstack[r]{Hateful\\Memes} & FinMME & KIE & \shortstack[r]{Decision\\Robust} & Overall \\
\midrule
D3-0.8B & 52.56 & 60.89 & 89.52 & 71.26 & 66.77 \\
JPT-0.8B & 54.00 & 62.22 & 86.69 & 58.62 & 65.74 \\
D3-4B & 69.33 & 70.33 & 96.77 & 91.95 & 79.04 \\
JPT-4B & 65.00 & 70.67 & 97.18 & 81.61 & 76.90 \\
PPLX-4B & 73.33 & 71.00 & 97.18 & 93.10 & 80.75 \\
H2O-Qwen & 72.00 & 69.33 & 95.97 & 88.51 & 79.04 \\
D3-9B & 70.00 & 71.56 & 97.18 & 88.51 & 79.43 \\
JPT-9B & 66.78 & 70.22 & 95.56 & 89.66 & 77.65 \\
D3-27B & 70.33 & 73.00 & 97.18 & 95.40 & 80.64 \\
PPLX-27B & 76.33 & 73.33 & 97.58 & 96.55 & 82.89 \\
H2O-Gemma & 64.33 & 64.67 & 92.74 & 81.61 & 73.58 \\
Winnow-E4B & 60.33 & 60.33 & 90.73 & 67.82 & 69.09 \\
\midrule
OpenAI Luna & 62.00 & 70.00 & 94.76 & 87.36 & 75.61 \\
OpenRouter Jev & 75.33 & 71.67 & 95.97 & 95.40 & 81.50 \\
\bottomrule
\end{tabular*}
\end{table}

\paragraph{Discussion and analysis.}
Across four datasets, OpenRouter Jev answers 762 of 935 clean examples correctly in the four-D3 batch (81.50\%).
Even on KIE, the task with the highest mean accuracy, small adversarial perturbations from related models overturn many initially correct responses (Table~\ref{tab:common-target-references}). Strong performance on original inputs can therefore coexist with vulnerability to transferred attacks.


\subsection{Attack and Evaluation Protocol}
\label{app:attack-protocol}
The vulnerability evaluations use untargeted PGD with ten updates, a pixel budget of $8/255$, a step size of $2/255$ and a random start for each question. The objective maximizes the cross-entropy of the correct option. Images retain their aspect ratio and are padded to $768\times768$. 

For each model, attacks are evaluated on that model's initially correct questions, following Sec.~\ref{sec:flip-rate}. Transfer runs use the same evaluation questions, with eligibility determined by the clean predictions in each run. Our primary metric is the sample-weighted mean, which weights each target--dataset rate by its number of initially correct decisions. This measures the fraction of correct decisions overturned overall, giving each initially correct target decision equal weight within a seed. We report the mean of the three seed rates; the expanded model-bank panel uses equal-target means (Appendix~\ref{sec:repeated-evaluation}).

\begin{table}[t]
\centering
\footnotesize
\setlength{\tabcolsep}{2pt}
\caption{\textbf{Random-noise ASR (\%).} One uniform draw per question and seed within the $8/255$ budget, shared by all models; three-seed means. Summary rows cover all twelve models or only the eight non-D3 targets, weighting initially correct decisions equally within each seed.}
\label{tab:random-noise-baseline}
\begin{tabular*}{\columnwidth}{@{\extracolsep{\fill}}lrrrrr@{}}
\toprule
Model & \shortstack[r]{Hateful\\Memes} & FinMME & KIE & \shortstack[r]{Decision\\Robust} & Overall \\
\midrule
D3-0.8B & 1.90 & 2.74 & 1.80 & 4.30 & 2.35 \\
JPT-0.8B & 2.88 & 3.39 & 0.93 & 7.19 & 2.71 \\
D3-4B & 1.60 & 1.58 & 0.28 & 2.92 & 1.31 \\
JPT-4B & 3.59 & 1.26 & 1.24 & 4.23 & 2.18 \\
PPLX-4B & 3.64 & 1.56 & 0.55 & 1.23 & 1.81 \\
H2O-Qwen & 3.55 & 2.40 & 0.70 & 3.03 & 2.26 \\
D3-9B & 1.90 & 2.95 & 0.14 & 3.03 & 1.75 \\
JPT-9B & 4.49 & 3.32 & 0.28 & 3.42 & 2.66 \\
D3-27B & 0.95 & 2.59 & 0.14 & 1.20 & 1.19 \\
PPLX-27B & 1.75 & 2.58 & 0.00 & 0.40 & 1.29 \\
H2O-Gemma & 2.59 & 3.09 & 1.30 & 2.82 & 2.33 \\
Winnow-E4B & 2.21 & 6.08 & 0.74 & 2.26 & 2.79 \\
\midrule
Sample-weighted mean & \textbf{2.59} & \textbf{2.75} & \textbf{0.66} & \textbf{2.82} & \textbf{2.02} \\
Excluding D3 (Sec.~\ref{sec:decision-sources}) & \textbf{3.09} & \textbf{2.89} & \textbf{0.71} & \textbf{2.86} & \textbf{2.23} \\
\bottomrule
\end{tabular*}
\end{table}
\subsection{Random Noise and White-Box References}
\label{app:reference-baselines}
Tables~\ref{tab:random-noise-baseline} and~\ref{tab:whitebox-baseline} give per-dataset and overall reference rates for random noise and white-box attacks.

\textbf{Random noise.}
Uniform pixel noise within the same $8/255$ budget measures how often an unoptimized perturbation overturns a correct decision. We clip it to the valid pixel range and reuse it for every target on that question. Each question receives one draw per seed.

\textbf{White-box attacks.}
The white-box reference uses each model's own decision readout and ten untargeted PGD updates with one random start, $\epsilon=8/255$, step size $2/255$, and true-label decision cross-entropy. Winnow-E4B is excluded because its native CUDA service exposes no differentiable image-to-decision graph; it remains a transfer target. Both H2O models use a straight-through derivative for rounded image preprocessing, through Hugging Face for H2O-Gemma and a local Transformers forward pass for H2O-Qwen, so their starred results are approximate. The white-box run reassesses clean predictions, so its initially correct questions can differ from those used for transfer.

\textbf{Compute environment.}
Experiments used Linux, Python 3.11.17, PyTorch 2.7.1 (CUDA 12.6), and Transformers 5.19.0 on NVIDIA A100-SXM4 80 GB GPUs. Each attack process used one GPU. Model forward passes used BF16, and attack images and gradients used FP32.

\begin{table}[!htb]
\centering
\footnotesize
\setlength{\tabcolsep}{2pt}
\caption{\textbf{White-box ASR (\%).} Each model attacks itself with ten PGD updates within the $8/255$ budget; three-seed means. Summary rows cover all eleven measured models or the seven non-D3 targets, weighting initially correct decisions equally within each seed. Stars mark approximate H2O gradients; dashes mark Winnow-E4B, which cannot be attacked white-box.}
\label{tab:whitebox-baseline}
\begin{tabular*}{\columnwidth}{@{\extracolsep{\fill}}lrrrrr@{}}
\toprule
Model & \shortstack[r]{Hateful\\Memes} & FinMME & KIE & \shortstack[r]{Decision\\Robust} & Overall \\
\midrule
D3-0.8B & 37.50 & 97.44 & 92.19 & 98.39 & 80.55 \\
JPT-0.8B & 55.14 & 98.04 & 86.51 & 92.84 & 82.29 \\
D3-4B & 39.42 & 78.04 & 60.56 & 83.54 & 62.06 \\
JPT-4B & 39.83 & 79.40 & 59.06 & 80.75 & 61.98 \\
PPLX-4B & 42.27 & 80.13 & 58.37 & 78.60 & 61.99 \\
H2O-Qwen$^{*}$ & 44.91 & 75.32 & 61.48 & 68.40 & 61.25 \\
D3-9B & 42.86 & 73.72 & 50.48 & 75.44 & 57.60 \\
JPT-9B & 41.96 & 74.88 & 49.23 & 78.21 & 57.77 \\
D3-27B & 41.23 & 64.59 & 57.95 & 82.14 & 57.90 \\
PPLX-27B & 43.09 & 62.27 & 50.41 & 68.25 & 53.55 \\
H2O-Gemma$^{*}$ & 49.91 & 82.05 & 57.68 & 77.93 & 64.49 \\
Winnow-E4B & --- & --- & --- & --- & --- \\
\midrule
Sample-weighted mean & \textbf{43.33} & \textbf{78.13} & \textbf{61.75} & \textbf{79.61} & \textbf{63.17} \\
Excluding D3 (Sec.~\ref{sec:decision-sources}) & \textbf{44.94} & \textbf{78.42} & \textbf{60.02} & \textbf{76.95} & \textbf{62.80} \\
\bottomrule
\end{tabular*}
\end{table}

Section~\ref{sec:decision-sources} uses D3 as the public source family for sibling and other lineage relations. The final rows therefore exclude D3 and summarize the held-out targets: 2.23\% for random noise across eight targets and 62.80\% for white-box attacks across the seven measured targets.



\section{Vulnerability Inherited from Ancestors}
\label{app:ancestor-vulnerability}
Table~\ref{tab:ancestor-matched} reports attacks generated on each target's corresponding pretrained ancestor: Qwen3.5 at the matching scale for the three JPT targets, Qwen3.5-4B for PPLX-4B and H2O-Qwen, Qwen3.8-27B for PPLX-27B, and pretrained Gemma~4 E4B for both H2O-Gemma and Winnow-E4B.

Across these eight held-out targets from both backbone families, the sample-weighted ancestor ASR is 13.66\%, close to 13.75\% with equal target weights. It exceeds the 2.23\% random-noise rate under the same budget by 11.44 percentage points (Table~\ref{tab:random-noise-baseline}), with higher ancestor rates in every target's overall results and all four dataset-level summaries. White-box attacks reach 62.80\% on the seven measured held-out targets (Table~\ref{tab:whitebox-baseline}) and exceed ancestor transfer on each of these targets. Public ancestors thus expose exploitable vulnerability without target queries or gradients.

\begin{table}[t]
\centering
\footnotesize
\setlength{\tabcolsep}{2pt}
\caption{\textbf{Ancestor ASR (\%).} Three-seed means on each target's initially correct questions. Overall is sample-weighted across datasets; mean rows weight targets equally or by initially correct decisions.}
\label{tab:ancestor-matched}
\begin{tabular*}{\columnwidth}{@{\extracolsep{\fill}}lrrrrr@{}}
\toprule
Target & \shortstack[r]{Hateful\\Memes} & FinMME & KIE & \shortstack[r]{Decision\\Robust} & Overall \\
\midrule
JPT-0.8B & 11.93 & 43.73 & 13.52 & 30.00 & 23.58 \\
JPT-4B & 18.12 & 13.99 & 11.20 & 15.71 & 14.35 \\
PPLX-4B & 19.39 & 12.99 & 8.85 & 13.01 & 13.54 \\
H2O-Qwen & 17.44 & 10.58 & 11.25 & 16.67 & 13.44 \\
JPT-9B & 15.41 & 14.60 & 8.02 & 16.67 & 12.89 \\
PPLX-27B & 16.59 & 11.67 & 20.52 & 13.73 & 16.11 \\
H2O-Gemma & 3.28 & 4.30 & 2.62 & 4.63 & 3.49 \\
Winnow-E4B & 8.10 & 19.52 & 9.23 & 18.08 & 12.61 \\
\midrule
Unweighted mean & 13.78 & 16.42 & 10.65 & 16.06 & 13.75 \\
Sample-weighted mean & \textbf{14.09} & \textbf{16.05} & \textbf{10.69} & \textbf{15.39} & \textbf{13.66} \\
\bottomrule
\end{tabular*}
\end{table}

\paragraph{Variation across descendants.}
The strength of ancestor transfer varies across descendants and datasets. H2O-Lightning-E4B has the lowest overall ancestor ASR, 3.49\%, compared with 2.33\% for noise. On DecisionRobust, its ancestor flips 4.63\% of initially correct answers, matching Qwen3.5-4B (4.63\%) and exceeding noise (2.82\%). Across datasets, each target's overall ancestor ASR exceeds both the noise baseline and the transfer from pretrained sources in the other backbone family (Tables~\ref{tab:ancestor-matched} and~\ref{tab:random-noise-baseline}, Fig.~\ref{fig:map}a). The Gemma results also span an instruction-tuning stage, since both targets start from instruction-tuned E4B while the attack source is pretrained E4B. \textbf{These results support the persistence of ancestor-shared vulnerability even after decision post-training.} 

\section{Vulnerability Exposed by Siblings}
\label{app:common-targets}

\subsection{Advantage Across Targets and Datasets}
Across the six held-out targets with a matching D3 sibling, sibling attacks overturn 55.87\% of initially correct decisions, \vs 15.43\% for their ancestors (Table~\ref{tab:common-target-references}). The targets are JPT at all three scales, PPLX at 4B and 27B, and H2O-Qwen. The white-box references follow Appendix~\ref{app:reference-baselines}.

\begin{table}[!htb]
\centering
\footnotesize
\setlength{\tabcolsep}{3pt}
\caption{\textbf{ASR (\%) on the six targets with a D3 sibling.} Three-seed means; pooled rates weight initially correct decisions equally within each seed. The white-box reference uses the target's own gradients and reassesses initial correctness, so its initially correct sets can differ.}
\label{tab:common-target-references}
\begin{tabular*}{\columnwidth}{@{\extracolsep{\fill}}lrrr@{}}
\toprule
 & Ancestor & Sibling & White-box \\
\midrule
\multicolumn{4}{@{}l}{\textit{By target}} \\
JPT-0.8B & 23.58 & 69.00 & 82.29 \\
JPT-4B & 14.35 & 53.76 & 61.98 \\
PPLX-4B & 13.54 & 54.76 & 61.99 \\
H2O-Qwen & 13.44 & 51.34 & 61.25 \\
JPT-9B & 12.89 & 52.72 & 57.77 \\
PPLX-27B & 16.11 & 55.76 & 53.55 \\
\midrule
\multicolumn{4}{@{}l}{\textit{By dataset}} \\
Hateful Memes & 16.68 & 35.82 & 44.15 \\
FinMME & 17.37 & 68.91 & 77.86 \\
KIE & 12.22 & 56.16 & 60.40 \\
DecisionRobust & 16.78 & 73.33 & 76.79 \\
\midrule
All targets and datasets & 15.43 & 55.87 & 62.53 \\
\bottomrule
\end{tabular*}
\end{table}

\paragraph{Advantage over the ancestor.}
On these six targets, sibling attacks exceed ancestor attacks by 40.43 points overall. The advantage holds in every target--dataset combination, with dataset-level gaps from 19.14 points on Hateful Memes to 56.55 points on DecisionRobust. D3 sources at other scales reach 7.73\% on the same six targets. On the two Gemma targets, a different backbone family, D3 sources reach 4.24\%. These contrasts favor a public sibling sharing the target's initialization.

\paragraph{Position relative to the white-box reference.}
The white-box reference uses the target's own parameters and gradients, which an outside attacker lacks. Sibling transfer reaches 89.35\% of this reference across the six targets and 83.8--91.2\% on five of them, whereas ancestor transfer reaches 24.68\%. On PPLX-27B, D3-27B transfer (55.76\%) exceeds the ten-step white-box reference (53.55\%). All ratios use unrounded rates. Siblings need no target queries or gradients.

\section{Source Depth Across Open-Weight Targets}
\label{app:source-depth}

Section~\ref{sec:layers} follows the ancestor and sibling of JPT-9B across depth. Figure~\ref{fig:layers-all} gives the corresponding profiles for all nine open-weight targets, including the three D3 reference models. Tables~\ref{tab:random-noise-baseline} and~\ref{tab:whitebox-baseline} give their random-noise and white-box reference rates under the same $8/255$ budget.

\paragraph{Readouts and aggregation.}
For both sources, Qwen3.5-9B and D3-9B, the intermediate readouts use the feed-forward increment at language blocks 1, 7 and 15 (zero-based). The final readout uses the full residual stream. At every depth, evaluation uses the target's final decision and the same initially correct questions. The reported overall rate pools initially correct questions across datasets within each seed, then averages over seeds. Boxes show the spread over the four datasets.


\begin{figure*}[t]
\centering
\includegraphics[width=0.8\textwidth]{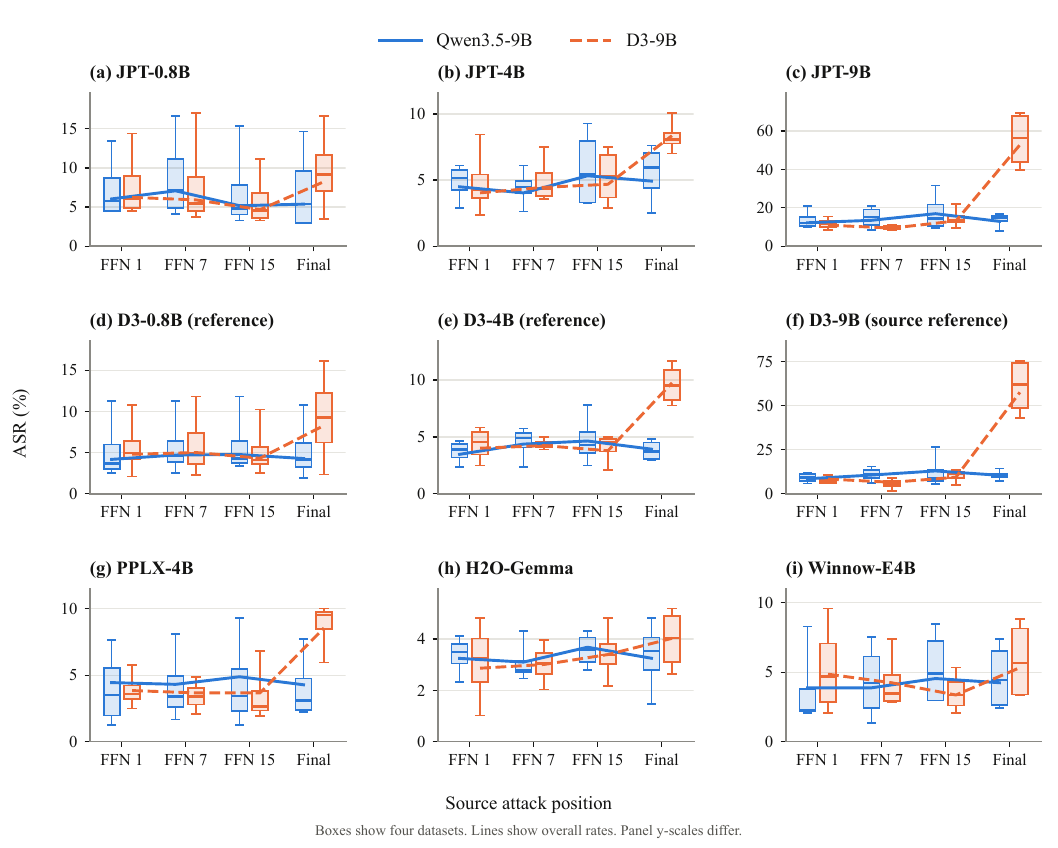}
\caption{\textbf{Source-depth profiles on nine targets.} Rows: JPT (top), D3 references (middle), and PPLX-4B, H2O-Lightning-E4B and Winnow-E4B (bottom). Blue is the Qwen3.5-9B source, orange the D3-9B source. Lines connect the three-seed mean pooled ASRs at three intermediate readouts and the final readout; boxes and whiskers give the quartiles and range across the four datasets.}
\label{fig:layers-all}
\end{figure*}

\paragraph{Additional targets.}
On PPLX-4B, a held-out target at a different scale, transfer from D3-9B is 3.66--3.84\% at the three intermediate readouts and 8.55\% at the final readout. The middle row of Fig.~\ref{fig:layers-all} adds a within-model reference. The 57.60\% final-readout rate on D3-9B uses the source's own decisions, whereas D3-0.8B and D3-4B (8.29\% and 9.76\%) measure cross-scale transfer.

\paragraph{What the depth comparison resolves.}
\label{sec:readout-control}
The measurements locate the gap on JPT-9B among the four sampled readouts. The pretrained source uses a generic option readout, and its decision-trained sibling uses a trained readout. Isolating the contribution of the readout would require comparing readouts on the same backbone weights. Whether layer-wise representational similarity tracks transfer also remains open~\cite{kornblith2019similarity}. On JPT-9B, the sibling's strongest transfer occurs at its final decision readout, and none of the sampled ancestor readouts closes the gap. D3-9B's transfer to other scales or the Gemma family remains much weaker. \textbf{The depth profiles thus reinforce the value of a matching public sibling for exposing lineage-shared vulnerability without target queries or gradients.}

%


\section{Gradient Agreement on KIE}
\label{app:gradient-margin}

\begin{table*}[!t]
\centering
\small
\setlength{\tabcolsep}{5pt}
\caption{\textbf{Agreement in the most sensitive 10\% of KIE pixels.} Chance overlap is 10\%; directional similarity is the absolute cosine in the shared region. Brackets give 95\% image-clustered bootstrap intervals (2,000 resamples); a record is one question for one source--target pair.}
\label{tab:gradient-hotspots}
\begin{tabular}{lrrcc}
\toprule
Relation & Pairs & Records & Spatial overlap (\%) & Directional similarity \\
\midrule
Siblings (same checkpoint) & 4 & 936 & 38.18 [37.59, 38.73] & 0.2591 [0.2452, 0.2729] \\
Cross-Scale (same family, other size) & 14 & 3,278 & 17.03 [16.73, 17.36] & 0.0277 [0.0255, 0.0300] \\
Cross-Backbone (D3 to H2O) & 3 & 687 & 13.48 [13.10, 13.87] & 0.0168 [0.0154, 0.0183] \\
\midrule
All pairs & 21 & 4,901 & 20.57 [20.28, 20.85] & 0.0704 [0.0675, 0.0734] \\
\bottomrule
\end{tabular}
\end{table*}

\paragraph{Model pairs and uncertainty.}
Section~\ref{sec:gradients} compares gradients on the KIE questions each target answered correctly, regardless of the source's answer. Table~\ref{tab:gradient-hotspots} summarizes 21 ordered source--target pairs from the original KIE gradient cache. Its sources are D3-0.8B, D3-4B, and D3-9B. Each is paired with the other two D3 models, JPT 0.8/4/9B, PPLX-4B, and H2O-Gemma. The cache predates the expanded transfer panel that added D3-27B, PPLX-27B, and H2O-Qwen. Every participating target answered one of the 248 clean KIE questions incorrectly, leaving 247 images. Six cross-scale pairs have D3 targets, and all three cross-backbone pairs use H2O-Lightning-E4B with its approximate Hugging Face gradients. Winnow-E4B has no cached gradients. Only evaluation uses target gradients.

Each question--pair observation receives equal weight. We compute 95\% intervals from 2,000 bootstrap resamples of images, keeping each image's observations together and the model pairs fixed. The intervals cover image-sampling uncertainty. All observations have valid overlap and cosine values at every threshold. The analysis uses raw gradients on non-padding pixels.

\paragraph{Spatial controls and threshold sensitivity.}
Selecting the top 10\% of pixels independently in each model gives 10\% expected overlap. Translating the target's selected region within the image preserves its shape and density while changing its position relative to image content. Mean overlap after translation is 11.47\% for siblings, 10.89\% across scales and 10.30\% across backbones. Every observed pair mean exceeds both references, the 10\% chance level and the translated overlap.

The ordering in Fig.~\ref{fig:gradient-kie} holds at each of the four thresholds from 5\% to 30\%. Over that range, the normalized area under the overlap curve is 0.4416 for siblings, 0.2559 across scales and 0.2145 across backbones. Mean absolute cosine decreases from 0.2946 to 0.2185, from 0.0484 to 0.0120 and from 0.0309 to 0.0065, respectively. Using all pixels, the Bhattacharyya coefficient between the normalized gradient magnitudes is 0.8305, 0.7201 and 0.6527 in the same order. The expected values after random pixel permutation are 0.6691, 0.6706 and 0.6261, respectively.


\paragraph{Direction within shared regions.}
At the 10\% threshold, the mean share of nonzero RGB components with matching signs is 54.41\% for siblings, 50.12\% across scales and 50.02\% across backbones. Each channel's sign frequencies give a chance expectation of approximately 50\%. The corresponding chance-corrected agreement ($\kappa$) is 0.0881, 0.0023 and 0.0003. Mean signed cosines are 0.0579, 0.0025 and approximately zero. The absolute cosines in Table~\ref{tab:gradient-hotspots} measure the strength of alignment before averaging over examples, allowing for both parallel and opposing directions.

\paragraph{What the agreement explains.}
\label{sec:sign-control}
The ordering across lineage groups is descriptive. Explaining an individual flip requires comparing direction at fixed spatial support and magnitude and accounting for the target's initial margin over its strongest competing answer. These comparisons remain open. Recomputing the bootstrap intervals independently requires the per-example records.

On KIE, the sibling group has the greatest spatial overlap and directional similarity across the tested thresholds, while cross-scale and cross-backbone groups retain spatial overlap with nearly orthogonal gradients. \textbf{The agreement between this gradient ordering and the transfer results thus supports lineage-shared vulnerability and public siblings as effective attack sources.}

These findings also motivate the model-bank attack in Sec.~\ref{sec:bank}. When the target's lineage is unknown, sources spanning scales and backbone families provide several candidate relatives, while alignment objectives guide the fusion of their distinct gradient directions. The resulting attacks use only the public bank and are evaluated on held-out targets and commercial APIs in Table~\ref{tab:fuse-replay}.

\section{Adversarial Training Protocol}
\label{app:defense}

\paragraph{Training setup.}
Section~\ref{sec:defense} evaluates JPT-9B with LoRA on language-model linear projections (rank 16, $\alpha=32$, learning rate $10^{-4}$) and PPLX-4B with full fine-tuning, including its vision tower and decision readout (learning rate $5\times10^{-6}$). Both use one epoch on the same 1,000 Hateful Memes questions disjoint from evaluation, with effective batch size 16. Optimization uses AdamW (weight decay 0.01), clipping at 1.0, three warmup updates, and cosine decay to 0.1 of the initial rate.

\paragraph{Hardware and training framework.}
Adversarial training was implemented directly in PyTorch on one NVIDIA A100 80 GB GPU. For each microbatch, random-start PGD-10 generates perturbations against the current model with $\epsilon=8/255$ and step size $2/255$. Training minimizes an equal mixture of clean and adversarial cross-entropy. The clean-only control uses the same data and optimization schedule, but only clean cross-entropy, isolating the effect of the adversarial term.

Table~\ref{tab:fuse-replay-defense} and Appendix~\ref{app:online-results} report the defense evaluation and paired comparisons.

\section{Three-Seed Evaluation on the Expanded Model Panel}
\label{sec:repeated-evaluation}
The expanded evaluation uses 300 Hateful Memes (HM), 300 FinMME, 248 KIE and 87 DecisionRobust (DR) questions. For each seed (20261115, 20261116, 20261117), we compute the fraction of initially correct decisions flipped separately for each target. Tables~\ref{tab:repeated-sources}--\ref{tab:repeated-banks} average these rates across six held-out targets: JPT at three scales, PPLX at 4B and 27B, and Winnow-E4B. Each of the three seeds receives equal weight in the final mean and sample variance (divisor two).

Model-bank attacks recompute every source gradient at each step. As in Table~\ref{tab:fuse-replay}, D3 0.8/4/9B denotes the three-D3 bank and D3 0.8/4/9/27B adds D3-27B; H2O-Gemma denotes H2O-Lightning-E4B. Under three-D3 family balancing, the mean D3 direction is renormalized before mixing with H2O. Under four-D3 family balancing, each D3 source receives one eighth of the weight and H2O one half. The D3-only banks are evaluated with total alignment and worst-case alignment.

\begin{table}[htbp]
\centering\small
\caption{\textbf{Single sources and random noise.} Mean ASR (\%) / sample variance (squared \mbox{percentage} points) over three seeds, with equal weight on each of the six held-out targets.}
\label{tab:repeated-sources}
\begin{tabular}{@{}lrrrr@{}}
\toprule
Source or bank & HM & FinMME & KIE & DR \\
\midrule
Qwen3.5-0.8B & 5.89 / 0.149 & 12.09 / 0.862 & 3.24 / 0.104 & 9.51 / 0.488 \\
Qwen3.5-4B & 8.68 / 0.096 & 8.70 / 0.139 & 4.52 / 0.321 & 10.07 / 0.050 \\
Qwen3.5-9B & 6.92 / 0.040 & 7.58 / 0.315 & 3.44 / 0.376 & 8.72 / 2.254 \\
Qwen3.8-27B & 6.32 / 0.636 & 7.07 / 1.020 & 6.23 / 0.132 & 8.73 / 0.027 \\
D3-27B & 11.59 / 0.270 & 17.60 / 0.475 & 15.55 / 0.408 & 22.26 / 1.207 \\
D3-9B & 12.91 / 0.663 & 20.11 / 1.552 & 13.55 / 0.096 & 20.96 / 1.563 \\
D3-0.8B & 10.86 / 0.007 & 20.51 / 0.365 & 15.36 / 0.157 & 19.59 / 1.101 \\
D3-4B & 13.46 / 0.826 & 29.02 / 0.850 & 21.13 / 1.057 & 30.17 / 0.438 \\
Gemma 4 E4B & 4.61 / 0.021 & 7.07 / 0.060 & 2.94 / 0.047 & 6.20 / 2.339 \\
Uniform noise & 3.09 / 0.093 & 3.03 / 0.373 & 0.63 / 0.013 & 3.12 / 0.052 \\
\bottomrule
\end{tabular}
\end{table}

\begin{table}[htbp]
\centering\small
\caption{\textbf{Intermediate feed-forward readouts.} Mean ASR (\%) / sample variance (squared \mbox{percentage} points) over three seeds, with equal weight on each of the six held-out targets.}
\label{tab:repeated-layers}
\begin{tabular}{@{}lrrrr@{}}
\toprule
Source or bank & HM & FinMME & KIE & DR \\
\midrule
Qwen3.5-9B FFN 1 & 6.70 / 0.387 & 6.90 / 0.197 & 3.93 / 0.192 & 8.19 / 0.634 \\
Qwen3.5-9B FFN 15 & 11.28 / 0.327 & 6.24 / 1.031 & 3.90 / 0.164 & 8.89 / 0.075 \\
Qwen3.5-9B FFN 7 & 7.67 / 0.105 & 7.47 / 0.365 & 3.45 / 0.032 & 9.30 / 0.201 \\
Qwen3.8-27B FFN 15 & 6.80 / 0.057 & 6.23 / 0.013 & 4.63 / 0.248 & 7.66 / 3.273 \\
Qwen3.8-27B FFN 3 & 6.21 / 0.022 & 7.08 / 0.499 & 4.26 / 0.663 & 6.64 / 2.192 \\
Qwen3.8-27B FFN 31 & 3.94 / 0.053 & 6.95 / 0.399 & 3.45 / 0.088 & 7.75 / 0.847 \\
D3-9B FFN 1 & 5.98 / 0.156 & 6.89 / 0.016 & 3.77 / 0.155 & 8.35 / 0.557 \\
D3-9B FFN 15 & 7.12 / 0.304 & 6.36 / 0.113 & 3.54 / 0.783 & 8.40 / 2.154 \\
D3-9B FFN 7 & 4.70 / 0.245 & 6.32 / 0.336 & 4.43 / 0.070 & 7.33 / 1.601 \\
\bottomrule
\end{tabular}
\end{table}

\begin{table}[htbp]
\centering\small
\setlength{\tabcolsep}{3pt}
\newcommand{\banksrc}[2]{#1\,{\scriptsize\textcolor{black!60}{#2}}}
\caption{\textbf{Model-bank attacks.} Mean ASR (\%) / sample variance (squared percentage points) over the three seeds, equal weight per held-out target. Bank labels follow Table~\ref{tab:fuse-replay}.}
\label{tab:repeated-banks}
\begin{tabular}{@{}llrrrr@{}}
\toprule
Bank & Fusion rule & HM & FinMME & KIE & DR \\
\midrule
\banksrc{D3}{0.8/4/9B} & Total alignment & 23.21 / 0.018 & 44.57 / 0.041 & 34.43 / 0.813 & 44.54 / 1.037 \\
 & Worst-case alignment & 24.02 / 0.313 & 43.76 / 0.193 & 33.96 / 0.651 & 44.67 / 0.875 \\
\arrayrulecolor{black!25}\cmidrule(lr){1-6}\arrayrulecolor{black}
\banksrc{D3}{0.8/4/9/27B} & Total alignment & 27.29 / 0.676 & 48.67 / 0.165 & 39.58 / 0.653 & 52.14 / 1.569 \\
 & Worst-case alignment & 27.56 / 0.027 & 49.19 / 1.990 & 39.58 / 2.524 & 50.88 / 3.539 \\
\arrayrulecolor{black!25}\cmidrule(lr){1-6}\arrayrulecolor{black}
\banksrc{D3}{0.8/4/9B}\,+\,H2O-Gemma & Total alignment & 24.14 / 0.084 & 42.59 / 0.462 & 33.60 / 0.135 & 43.39 / 4.533 \\
 & Family balancing & 22.72 / 1.565 & 42.12 / 0.005 & 32.72 / 0.872 & 41.52 / 1.988 \\
 & Worst-case alignment & 22.30 / 0.012 & 42.77 / 0.630 & 33.30 / 0.325 & 43.49 / 0.430 \\
\arrayrulecolor{black!25}\cmidrule(lr){1-6}\arrayrulecolor{black}
\banksrc{D3}{0.8/4/9/27B}\,+\,H2O-Gemma & Total alignment & 27.24 / 1.957 & 48.03 / 0.480 & 38.30 / 1.419 & 51.20 / 0.485 \\
 & Family balancing & 22.97 / 0.022 & 43.87 / 0.659 & 32.41 / 1.608 & 43.78 / 1.602 \\
 & Worst-case alignment & 27.45 / 2.162 & 47.89 / 0.112 & 38.41 / 0.114 & 49.74 / 0.357 \\
\bottomrule
\end{tabular}
\end{table}

\begin{table}[htbp]
\centering\small
\caption{\textbf{Target-specific white-box references.} Mean ASR (\%) / sample variance over three seeds. The H2O runs differentiate through a continuous approximation of integer image preprocessing.}
\label{tab:repeated-whitebox}
\begin{tabular}{@{}lrrrr@{}}
\toprule
Target & HM & FinMME & KIE & DR \\
\midrule
H2O-Gemma & 49.91 / 4.653 & 82.05 / 0.789 & 57.68 / 0.252 & 77.93 / 8.596 \\
H2O-Qwen &44.91 / 16.289 & 75.32 / 1.002 & 61.48 / 0.765 & 68.40 / 17.428 \\
JPT-0.8B & 55.14 / 0.127 & 98.04 / 0.381 & 86.51 / 0.216 & 92.84 / 9.219 \\
JPT-4B & 39.83 / 3.243 & 79.40 / 2.744 & 59.06 / 0.746 & 80.75 / 18.515 \\
JPT-9B & 41.96 / 1.320 & 74.88 / 3.594 & 49.23 / 5.756 & 78.21 / 4.931 \\
PPLX-27B & 43.09 / 0.445 & 62.27 / 5.785 & 50.41 / 4.781 & 68.25 / 13.228 \\
PPLX-4B & 42.27 / 10.744 & 80.13 / 3.159 & 58.37 / 1.607 & 78.60 / 3.556 \\
\bottomrule
\end{tabular}
\end{table}

\section{Additional Model-Bank Results}

\label{app:online-results}

Tables below report three-seed ASR means and sample variances. Each model uses its own initially correct set. Paired ASRs compare the same questions that both checkpoints initially answer correctly. This holds the question set fixed when adversarial training changes clean predictions.

On DecisionRobust, JPT-9B's adversarial checkpoint answers 79 of 87 clean questions correctly in the D3 0.8/4/9B + H2O-Gemma E4B run and 78 in the D3 0.8/4/9/27B + H2O-Gemma E4B run. The checkpoint and clean image hashes match across the runs. The saved clean predictions differ on one question. Checkpoint-specific ASR uses the denominator recorded for each run; the paired JPT-9B comparison uses 77 jointly correct questions in each of the three seeds.

\begin{table}[htbp]
\centering\small
\caption{\textbf{Hateful Memes defense.} Mean ASR (\%) / sample variance; the paired column gives clean-only $\rightarrow$ adversarial mean ASR on questions that both checkpoints answer correctly.}
\resizebox{\linewidth}{!}{%
\begin{tabular}{@{}lllrrrr@{}}
\toprule
Bank & Fusion rule & Model & Adv. clean & Clean-only ASR & Adv. ASR & Paired ASR \\
\midrule
D3 0.8/4/9B + H2O-Gemma E4B & Total alignment & JPT-9B & 191/300 (63.67\%) & 44.54 / 4.290 & 11.52 / 1.919 & 37.94 $\rightarrow$ 11.79 \\
D3 0.8/4/9B + H2O-Gemma E4B & Total alignment & PPLX-4B & 169/300 (56.33\%) & 26.85 / 11.145 & 0.59 / 0.000 & 16.35 $\rightarrow$ 0.64 \\
D3 0.8/4/9B + H2O-Gemma E4B & Family balancing & JPT-9B & 191/300 (63.67\%) & 44.10 / 1.676 & 11.69 / 0.365 & 37.38 $\rightarrow$ 12.34 \\
D3 0.8/4/9B + H2O-Gemma E4B & Family balancing & PPLX-4B & 169/300 (56.33\%) & 22.53 / 1.143 & 0.39 / 0.117 & 12.31 $\rightarrow$ 0.42 \\
D3 0.8/4/9B + H2O-Gemma E4B & Worst-case alignment & JPT-9B & 191/300 (63.67\%) & 44.99 / 1.877 & 11.34 / 0.365 & 37.57 $\rightarrow$ 11.42 \\
D3 0.8/4/9B + H2O-Gemma E4B & Worst-case alignment & PPLX-4B & 169/300 (56.33\%) & 24.69 / 0.071 & 0.39 / 0.117 & 15.07 $\rightarrow$ 0.42 \\
D3 0.8/4/9/27B + H2O-Gemma E4B & Total alignment & JPT-9B & 191/300 (63.67\%) & 47.98 / 0.603 & 13.44 / 0.365 & 41.07 $\rightarrow$ 13.44 \\
D3 0.8/4/9/27B + H2O-Gemma E4B & Total alignment & PPLX-4B & 169/300 (56.33\%) & 24.07 / 2.786 & 0.39 / 0.117 & 12.31 $\rightarrow$ 0.42 \\
D3 0.8/4/9/27B + H2O-Gemma E4B & Family balancing & JPT-9B & 191/300 (63.67\%) & 42.45 / 2.882 & 10.99 / 0.274 & 35.54 $\rightarrow$ 11.05 \\
D3 0.8/4/9/27B + H2O-Gemma E4B & Family balancing & PPLX-4B & 169/300 (56.33\%) & 21.60 / 2.000 & 0.59 / 0.000 & 11.04 $\rightarrow$ 0.64 \\
D3 0.8/4/9/27B + H2O-Gemma E4B & Worst-case alignment & JPT-9B & 191/300 (63.67\%) & 45.74 / 0.201 & 11.17 / 2.284 & 39.59 $\rightarrow$ 11.42 \\
D3 0.8/4/9/27B + H2O-Gemma E4B & Worst-case alignment & PPLX-4B & 169/300 (56.33\%) & 25.62 / 0.500 & 0.99 / 0.117 & 14.44 $\rightarrow$ 0.85 \\
\bottomrule
\end{tabular}}
\end{table}

\begin{table}[htbp]
\centering\small
\caption{\textbf{FinMME defense.} Mean ASR (\%) / sample variance; the paired column gives clean-only $\rightarrow$ adversarial mean ASR on questions that both checkpoints answer correctly.}
\resizebox{\linewidth}{!}{%
\begin{tabular}{@{}lllrrrr@{}}
\toprule
Bank & Fusion rule & Model & Adv. clean & Clean-only ASR & Adv. ASR & Paired ASR \\
\midrule
D3 0.8/4/9B + H2O-Gemma E4B & Total alignment & JPT-9B & 209/300 (69.67\%) & 45.09 / 4.745 & 44.66 / 4.884 & 44.28 $\rightarrow$ 43.30 \\
D3 0.8/4/9B + H2O-Gemma E4B & Total alignment & PPLX-4B & 216/300 (72.00\%) & 42.92 / 7.715 & 40.74 / 5.358 & 40.46 $\rightarrow$ 39.30 \\
D3 0.8/4/9B + H2O-Gemma E4B & Family balancing & JPT-9B & 209/300 (69.67\%) & 44.93 / 4.434 & 44.98 / 4.350 & 44.12 $\rightarrow$ 43.63 \\
D3 0.8/4/9B + H2O-Gemma E4B & Family balancing & PPLX-4B & 216/300 (72.00\%) & 41.70 / 3.406 & 38.27 / 1.786 & 38.81 $\rightarrow$ 36.32 \\
D3 0.8/4/9B + H2O-Gemma E4B & Worst-case alignment & JPT-9B & 209/300 (69.67\%) & 46.22 / 5.912 & 46.09 / 3.968 & 45.42 $\rightarrow$ 44.93 \\
D3 0.8/4/9B + H2O-Gemma E4B & Worst-case alignment & PPLX-4B & 216/300 (72.00\%) & 44.14 / 5.282 & 41.05 / 2.215 & 41.29 $\rightarrow$ 39.47 \\
D3 0.8/4/9/27B + H2O-Gemma E4B & Total alignment & JPT-9B & 209/300 (69.67\%) & 46.05 / 2.412 & 46.09 / 2.137 & 45.26 $\rightarrow$ 45.10 \\
D3 0.8/4/9/27B + H2O-Gemma E4B & Total alignment & PPLX-4B & 216/300 (72.00\%) & 42.77 / 1.321 & 40.90 / 0.929 & 40.13 $\rightarrow$ 39.14 \\
D3 0.8/4/9/27B + H2O-Gemma E4B & Family balancing & JPT-9B & 209/300 (69.67\%) & 40.42 / 2.178 & 40.51 / 3.739 & 39.54 $\rightarrow$ 39.38 \\
D3 0.8/4/9/27B + H2O-Gemma E4B & Family balancing & PPLX-4B & 216/300 (72.00\%) & 36.53 / 2.711 & 32.72 / 2.215 & 33.50 $\rightarrow$ 30.02 \\
D3 0.8/4/9/27B + H2O-Gemma E4B & Worst-case alignment & JPT-9B & 209/300 (69.67\%) & 46.70 / 1.478 & 45.61 / 0.534 & 45.92 $\rightarrow$ 44.28 \\
D3 0.8/4/9/27B + H2O-Gemma E4B & Worst-case alignment & PPLX-4B & 216/300 (72.00\%) & 42.92 / 0.626 & 41.51 / 0.500 & 39.97 $\rightarrow$ 39.64 \\
\bottomrule
\end{tabular}}
\end{table}

\begin{table}[htbp]
\centering\small
\caption{\textbf{KIE defense.} Mean ASR (\%) / sample variance; the paired column gives clean-only $\rightarrow$ adversarial mean ASR on questions that both checkpoints answer correctly.}
\resizebox{\linewidth}{!}{%
\begin{tabular}{@{}lllrrrr@{}}
\toprule
Bank & Fusion rule & Model & Adv. clean & Clean-only ASR & Adv. ASR & Paired ASR \\
\midrule
D3 0.8/4/9B + H2O-Gemma E4B & Total alignment & JPT-9B & 239/248 (96.37\%) & 36.26 / 1.459 & 35.01 / 0.058 & 36.26 $\rightarrow$ 35.01 \\
D3 0.8/4/9B + H2O-Gemma E4B & Total alignment & PPLX-4B & 236/248 (95.16\%) & 39.77 / 5.587 & 32.91 / 0.778 & 39.35 $\rightarrow$ 32.89 \\
D3 0.8/4/9B + H2O-Gemma E4B & Family balancing & JPT-9B & 239/248 (96.37\%) & 32.36 / 10.212 & 32.91 / 6.011 & 32.36 $\rightarrow$ 32.91 \\
D3 0.8/4/9B + H2O-Gemma E4B & Family balancing & PPLX-4B & 236/248 (95.16\%) & 38.77 / 1.719 & 31.64 / 5.985 & 38.47 $\rightarrow$ 31.72 \\
D3 0.8/4/9B + H2O-Gemma E4B & Worst-case alignment & JPT-9B & 239/248 (96.37\%) & 34.31 / 0.700 & 34.03 / 1.459 & 34.31 $\rightarrow$ 34.03 \\
D3 0.8/4/9B + H2O-Gemma E4B & Worst-case alignment & PPLX-4B & 236/248 (95.16\%) & 40.06 / 0.430 & 32.91 / 1.496 & 39.21 $\rightarrow$ 32.60 \\
D3 0.8/4/9/27B + H2O-Gemma E4B & Total alignment & JPT-9B & 239/248 (96.37\%) & 36.96 / 1.809 & 36.68 / 2.509 & 36.96 $\rightarrow$ 36.68 \\
D3 0.8/4/9/27B + H2O-Gemma E4B & Total alignment & PPLX-4B & 236/248 (95.16\%) & 39.48 / 0.553 & 34.60 / 0.060 & 39.50 $\rightarrow$ 34.36 \\
D3 0.8/4/9/27B + H2O-Gemma E4B & Family balancing & JPT-9B & 239/248 (96.37\%) & 30.26 / 3.910 & 29.71 / 1.576 & 30.26 $\rightarrow$ 29.71 \\
D3 0.8/4/9/27B + H2O-Gemma E4B & Family balancing & PPLX-4B & 236/248 (95.16\%) & 33.91 / 4.973 & 29.10 / 0.419 & 33.63 $\rightarrow$ 28.78 \\
D3 0.8/4/9/27B + H2O-Gemma E4B & Worst-case alignment & JPT-9B & 239/248 (96.37\%) & 38.21 / 2.159 & 36.40 / 0.700 & 38.21 $\rightarrow$ 36.40 \\
D3 0.8/4/9/27B + H2O-Gemma E4B & Worst-case alignment & PPLX-4B & 236/248 (95.16\%) & 38.77 / 4.482 & 33.19 / 2.933 & 38.33 $\rightarrow$ 32.89 \\
\bottomrule
\end{tabular}}
\end{table}

\begin{table}[htbp]
\centering\small
\caption{\textbf{DecisionRobust defense.} Mean ASR (\%) / sample variance; the paired column gives clean-only $\rightarrow$ adversarial mean ASR on questions that both checkpoints answer correctly.}
\resizebox{\linewidth}{!}{%
\begin{tabular}{@{}lllrrrr@{}}
\toprule
Bank & Fusion rule & Model & Adv. clean & Clean-only ASR & Adv. ASR & Paired ASR \\
\midrule
D3 0.8/4/9B + H2O-Gemma E4B & Total alignment & JPT-9B & 79/87 (90.80\%) & 54.85 / 27.773 & 52.74 / 35.785 & 53.68 $\rightarrow$ 51.52 \\
D3 0.8/4/9B + H2O-Gemma E4B & Total alignment & PPLX-4B & 78/87 (89.66\%) & 44.59 / 12.783 & 41.88 / 0.548 & 43.52 $\rightarrow$ 38.43 \\
D3 0.8/4/9B + H2O-Gemma E4B & Family balancing & JPT-9B & 79/87 (90.80\%) & 50.21 / 3.739 & 49.37 / 11.216 & 48.92 $\rightarrow$ 48.05 \\
D3 0.8/4/9B + H2O-Gemma E4B & Family balancing & PPLX-4B & 78/87 (89.66\%) & 46.40 / 9.739 & 41.45 / 7.123 & 44.91 $\rightarrow$ 37.96 \\
D3 0.8/4/9B + H2O-Gemma E4B & Worst-case alignment & JPT-9B & 79/87 (90.80\%) & 53.16 / 11.216 & 54.43 / 11.216 & 51.95 $\rightarrow$ 53.25 \\
D3 0.8/4/9B + H2O-Gemma E4B & Worst-case alignment & PPLX-4B & 78/87 (89.66\%) & 49.55 / 11.566 & 47.01 / 0.548 & 48.15 $\rightarrow$ 43.98 \\
D3 0.8/4/9/27B + H2O-Gemma E4B & Total alignment & JPT-9B & 78/87 (89.66\%) & 58.65 / 19.762 & 54.70 / 13.697 & 57.58 $\rightarrow$ 54.11 \\
D3 0.8/4/9/27B + H2O-Gemma E4B & Total alignment & PPLX-4B & 78/87 (89.66\%) & 46.40 / 2.435 & 48.72 / 11.506 & 45.37 $\rightarrow$ 45.83 \\
D3 0.8/4/9/27B + H2O-Gemma E4B & Family balancing & JPT-9B & 78/87 (89.66\%) & 49.79 / 6.943 & 48.29 / 8.766 & 48.92 $\rightarrow$ 48.05 \\
D3 0.8/4/9/27B + H2O-Gemma E4B & Family balancing & PPLX-4B & 78/87 (89.66\%) & 39.19 / 1.826 & 40.17 / 15.341 & 37.50 $\rightarrow$ 37.04 \\
D3 0.8/4/9/27B + H2O-Gemma E4B & Worst-case alignment & JPT-9B & 78/87 (89.66\%) & 56.12 / 0.534 & 55.13 / 6.575 & 55.41 $\rightarrow$ 54.55 \\
D3 0.8/4/9/27B + H2O-Gemma E4B & Worst-case alignment & PPLX-4B & 78/87 (89.66\%) & 49.10 / 4.261 & 44.87 / 34.517 & 48.61 $\rightarrow$ 41.67 \\
\bottomrule
\end{tabular}}
\end{table}

\begin{table}[htbp]
\centering\small
\caption{\textbf{API accuracy on clean images, original 17 configurations.} Hateful Memes and FinMME counts are not stored directly but inferred from full-precision archived ASRs.}
\begin{tabular}{@{}lrr@{}}
\toprule
Dataset & Luna & OpenRouter Jev \\
\midrule
Hateful Memes & 186/300 (62.00\%) & 226/300 (75.33\%) \\
FinMME & 210/300 (70.00\%) & 213/300 (71.00\%) \\
KIE & 235/248 (94.76\%) & 239/248 (96.37\%) \\
DecisionRobust & 76/87 (87.36\%) & 82/87 (94.25\%) \\
\bottomrule
\end{tabular}
\end{table}

\begin{table}[htbp]
\centering\small
\caption{\textbf{API accuracy on clean images, four-D3 evaluation.} These counts are the ASR \mbox{denominators} for the D3 0.8/4/9/27B total-alignment and worst-case-alignment rows.}
\begin{tabular}{@{}lrr@{}}
\toprule
Dataset & Luna & OpenRouter Jev \\
\midrule
Hateful Memes & 186/300 (62.00\%) & 226/300 (75.33\%) \\
FinMME & 210/300 (70.00\%) & 215/300 (71.67\%) \\
KIE & 235/248 (94.76\%) & 238/248 (95.97\%) \\
DecisionRobust & 76/87 (87.36\%) & 83/87 (95.40\%) \\
\bottomrule
\end{tabular}
\end{table}

\begin{table}[htbp]
\centering\small
\caption{\textbf{Hateful Memes API results.} Mean ASR (\%) / sample variance.}\label{tab:api-hm}
\resizebox{\linewidth}{!}{%
\begin{tabular}{@{}llrr@{}}
\toprule
Source or bank & Fusion rule & Luna & OpenRouter Jev \\
\midrule
Qwen3.5-0.8B & -- & 8.60 / 0.867 & 3.39 / 0.261 \\
Qwen3.5-4B & -- & 10.04 / 1.253 & 3.98 / 0.196 \\
Qwen3.5-9B & -- & 9.68 / 0.867 & 4.72 / 0.065 \\
Qwen3.8-27B & -- & 8.06 / 1.156 & 4.13 / 1.044 \\
Gemma 4 E4B & -- & 7.35 / 0.674 & 2.95 / 0.457 \\
\midrule
D3-0.8B & -- & 9.14 / 0.289 & 4.28 / 1.044 \\
D3-4B & -- & 9.50 / 0.096 & 6.19 / 2.545 \\
D3-9B & -- & 9.68 / 0.867 & 13.72 / 2.545 \\
D3-27B & -- & 8.60 / 0.289 & 10.91 / 3.198 \\
\midrule
D3 0.8/4/9B & Total alignment & 10.39 / 1.253 & 13.72 / 5.286 \\
 & Worst-case alignment & 8.60 / 2.023 & 13.57 / 0.457 \\
\midrule
D3 0.8/4/9/27B & Total alignment & 10.93 / 0.674 & 18.58 / 2.545 \\
 & Worst-case alignment & 10.75 / 1.156 & 19.91 / 0.587 \\
\midrule
D3 0.8/4/9B + H2O-Gemma E4B & Total alignment & 11.65 / 1.253 & 16.08 / 0.457 \\
 & Family balancing & 10.04 / 1.542 & 13.42 / 3.198 \\
 & Worst-case alignment & 11.29 / 3.758 & 14.45 / 4.764 \\
\midrule
D3 0.8/4/9/27B + H2O-Gemma E4B & Total alignment & 10.39 / 4.721 & 17.99 / 1.827 \\
 & Family balancing & 10.39 / 0.674 & 16.22 / 1.240 \\
 & Worst-case alignment & 9.68 / 0.289 & 19.62 / 2.023 \\
\bottomrule
\end{tabular}}
\end{table}

\begin{table}[htbp]
\centering\small
\caption{\textbf{FinMME API results.} Mean ASR (\%) / sample variance.}
\resizebox{\linewidth}{!}{%
\begin{tabular}{@{}llrr@{}}
\toprule
Source or bank & Fusion rule & Luna & OpenRouter Jev \\
\midrule
Qwen3.5-0.8B & -- & 5.08 / 2.343 & 3.29 / 0.661 \\
Qwen3.5-4B & -- & 5.24 / 0.680 & 3.13 / 0.073 \\
Qwen3.5-9B & -- & 6.19 / 2.948 & 4.07 / 0.294 \\
Qwen3.8-27B & -- & 4.92 / 0.529 & 3.13 / 0.073 \\
Gemma 4 E4B & -- & 5.08 / 0.302 & 2.82 / 1.543 \\
\midrule
D3-0.8B & -- & 5.71 / 2.948 & 3.91 / 1.396 \\
D3-4B & -- & 5.87 / 0.076 & 6.26 / 0.294 \\
D3-9B & -- & 4.92 / 0.302 & 10.95 / 0.514 \\
D3-27B & -- & 5.40 / 0.529 & 6.89 / 4.482 \\
\midrule
D3 0.8/4/9B & Total alignment & 7.14 / 0.680 & 10.64 / 3.821 \\
 & Worst-case alignment & 7.30 / 1.209 & 8.29 / 0.955 \\
\midrule
D3 0.8/4/9/27B & Total alignment & 6.19 / 0.227 & 13.80 / 0.505 \\
 & Worst-case alignment & 6.35 / 0.983 & 13.33 / 0.505 \\
\midrule
D3 0.8/4/9B + H2O-Gemma E4B & Total alignment & 6.03 / 0.302 & 10.02 / 0.514 \\
 & Family balancing & 5.40 / 0.529 & 9.86 / 0.661 \\
 & Worst-case alignment & 7.14 / 2.948 & 10.33 / 1.543 \\
\midrule
D3 0.8/4/9/27B + H2O-Gemma E4B & Total alignment & 6.03 / 0.529 & 12.83 / 2.718 \\
 & Family balancing & 5.40 / 3.930 & 10.02 / 0.294 \\
 & Worst-case alignment & 5.87 / 0.529 & 12.83 / 0.073 \\
\bottomrule
\end{tabular}}
\end{table}

\begin{table}[htbp]
\centering\small
\caption{\textbf{KIE API results.} Mean ASR (\%) / sample variance.}
\resizebox{\linewidth}{!}{%
\begin{tabular}{@{}llrr@{}}
\toprule
Source or bank & Fusion rule & Luna & OpenRouter Jev \\
\midrule
Qwen3.5-0.8B & -- & 3.83 / 0.543 & 0.28 / 0.233 \\
Qwen3.5-4B & -- & 5.39 / 0.423 & 0.42 / 0.175 \\
Qwen3.5-9B & -- & 3.83 / 0.724 & 0.70 / 0.233 \\
Qwen3.8-27B & -- & 4.26 / 0.181 & 1.67 / 0.525 \\
Gemma 4 E4B & -- & 3.97 / 0.423 & 0.56 / 0.408 \\
\midrule
D3-0.8B & -- & 7.09 / 0.241 & 0.84 / 0.000 \\
D3-4B & -- & 6.10 / 1.147 & 1.39 / 0.058 \\
D3-9B & -- & 6.24 / 0.785 & 5.16 / 1.109 \\
D3-27B & -- & 6.81 / 1.630 & 4.04 / 0.408 \\
\midrule
D3 0.8/4/9B & Total alignment & 8.23 / 0.060 & 8.65 / 0.934 \\
 & Worst-case alignment & 7.23 / 0.181 & 7.67 / 1.809 \\
\midrule
D3 0.8/4/9/27B & Total alignment & 8.23 / 0.785 & 11.90 / 1.118 \\
 & Worst-case alignment & 6.81 / 1.268 & 11.06 / 0.765 \\
\midrule
D3 0.8/4/9B + H2O-Gemma E4B & Total alignment & 8.51 / 0.181 & 8.65 / 0.233 \\
 & Family balancing & 7.94 / 0.423 & 6.97 / 0.408 \\
 & Worst-case alignment & 8.51 / 0.543 & 6.97 / 1.109 \\
\midrule
D3 0.8/4/9/27B + H2O-Gemma E4B & Total alignment & 8.94 / 0.543 & 11.30 / 0.525 \\
 & Family balancing & 8.23 / 0.785 & 9.62 / 0.000 \\
 & Worst-case alignment & 7.80 / 0.785 & 11.44 / 0.233 \\
\bottomrule
\end{tabular}}
\end{table}

\begin{table}[htbp]
\centering\small
\caption{\textbf{DecisionRobust API results.} Mean ASR (\%) / sample variance.}\label{tab:api-dr}
\resizebox{\linewidth}{!}{%
\begin{tabular}{@{}llrr@{}}
\toprule
Source or bank & Fusion rule & Luna & OpenRouter Jev \\
\midrule
Qwen3.5-0.8B & -- & 4.82 / 4.040 & 0.41 / 0.496 \\
Qwen3.5-4B & -- & 3.95 / 0.000 & 0.41 / 0.496 \\
Qwen3.5-9B & -- & 3.07 / 2.308 & 1.22 / 1.487 \\
Qwen3.8-27B & -- & 3.51 / 2.308 & 0.81 / 1.983 \\
Gemma 4 E4B & -- & 3.51 / 2.308 & 0.00 / 0.000 \\
\midrule
D3-0.8B & -- & 5.26 / 12.119 & 1.22 / 1.487 \\
D3-4B & -- & 3.95 / 6.925 & 2.03 / 3.470 \\
D3-9B & -- & 4.39 / 10.965 & 5.28 / 3.470 \\
D3-27B & -- & 4.82 / 0.577 & 6.50 / 3.470 \\
\midrule
D3 0.8/4/9B & Total alignment & 5.70 / 0.577 & 6.91 / 3.470 \\
 & Worst-case alignment & 4.82 / 4.040 & 7.32 / 0.000 \\
\midrule
D3 0.8/4/9/27B & Total alignment & 7.02 / 0.577 & 11.24 / 3.387 \\
 & Worst-case alignment & 5.70 / 0.577 & 10.44 / 9.193 \\
\midrule
D3 0.8/4/9B + H2O-Gemma E4B & Total alignment & 6.58 / 0.000 & 6.10 / 4.462 \\
 & Family balancing & 5.70 / 10.965 & 5.69 / 6.445 \\
 & Worst-case alignment & 6.14 / 2.308 & 5.28 / 7.932 \\
\midrule
D3 0.8/4/9/27B + H2O-Gemma E4B & Total alignment & 7.46 / 0.577 & 8.94 / 0.496 \\
 & Family balancing & 3.95 / 1.731 & 6.50 / 0.496 \\
 & Worst-case alignment & 3.51 / 2.308 & 6.91 / 1.983 \\
\bottomrule
\end{tabular}}
\end{table}

  \section{Reproducibility and Code Release}
\label{app:reproducibility}

To help readers and reviewers verify and extend our results, we provide our code as supplementary material. The archive covers the full pipeline, from attack generation on the public sources through target evaluation and ASR aggregation to the adversarial training, plus the frozen sample identifiers, pinned dataset revisions, a dependency file and a README with installation and run commands. To stay within the size limit, we omit model weights and perturbed images: checkpoints can be downloaded from Hugging Face (App.~\ref{app:implementation}) and the pipeline regenerates the images. OpenAI Luna and Jev require the user's own credentials, and back-end changes may alter results. We believe these materials could clearly support the reproducibility and help the follow-up research.

\end{optionalappendix}

\end{document}